\documentclass[%
article, two column,
superscriptaddress,
nofootinbib,
 amsmath,amssymb,amsthm,
 aps,
 preprintnumbers,
 prd,
floatfix,
longbibliography, dvipsnames,10pt]{revtex4-2}
\usepackage{amsthm}
\usepackage[main=english]{babel}
\usepackage{tikz}
\usetikzlibrary{calc,backgrounds,backgrounds,decorations.pathreplacing,arrows.meta}
\usepackage{qcircuit}

\usepackage[toc,page]{appendix}
\usepackage{amssymb}
\usepackage{graphicx} 
\usepackage{comment}

\usepackage{booktabs,siunitx}
\usepackage{subfig}
\usepackage{comment}
\usepackage{dcolumn}
\usepackage{siunitx}
\usepackage{dsfont}

\usepackage[utf8]{inputenc}
\usepackage[toc,page]{appendix}

\usepackage{ragged2e}
\usepackage{graphicx}
\usepackage{hyperref}

\definecolor{azure(colorwheel)}{rgb}{0.0, 0.5, 1.0}
\definecolor{babyblue}{rgb}{0.54, 0.81, 0.94}
\definecolor{cornflowerblue}{rgb}{0.39, 0.58, 0.93}
\definecolor{bordeaux}{RGB}{220,20,60}
\hypersetup{colorlinks=true,citecolor=azure(colorwheel),linkcolor=bordeaux,filecolor=bordeaux,urlcolor=azure(colorwheel),breaklinks=true}

\usepackage{soul}

\usepackage{physics}
\usepackage{bbold}
\usepackage{float}
\usepackage{hyphenat}
\usepackage[justification=justified]{caption}
\usepackage{orcidlink}
\usepackage{amssymb}

\usepackage{xcolor}

\newtheorem{theorem}{Theorem}
\newtheorem{corollary}{Corollary}

\newcommand{\identity}{\mathbb{I}}

\begin{document}
\title{Efficient Codesigned Bravyi--Kitaev Superfast Circuits for Fermionic Simulation on Heavy-Hex Hardware}

\preprint{CERN-TH-2026-332}

\author{Francesco Paganelli\orcidlink{0009-0003-5617-2637}} 
\email{francesco.paganelli@cern.ch}
\affiliation{European Organization for Nuclear Research (CERN), Geneva 1211, Switzerland}
\affiliation{Instituut-Lorentz, Universiteit Leiden, P.O. Box 9506, 2300 RA Leiden, The Netherlands}
\affiliation{$\langle aQa^{L}\rangle$ Applied Quantum Algorithms Leiden, The Netherlands}
\author{Michele Grossi\orcidlink{0000-0003-1718-1314}}
\affiliation{European Organization for Nuclear Research (CERN), Geneva 1211, Switzerland}
\noaffiliation
\author{Joana Fraxanet\orcidlink{0000-0003-3871-0510}}
\affiliation{IBM Research}
\author{Pedro Rivero\orcidlink{0000-0001-8609-8018}}
\affiliation{IBM Research}
\author{Vedran Dunjko\orcidlink{0000-0002-2632-7955}}
\affiliation{Instituut-Lorentz, Universiteit Leiden, P.O. Box 9506, 2300 RA Leiden, The Netherlands}
\affiliation{$\langle aQa^{L}\rangle$ Applied Quantum Algorithms Leiden, The Netherlands}
\author{Jordi Tura\orcidlink{0000-0002-6123-1422}}
\affiliation{Instituut-Lorentz, Universiteit Leiden, P.O. Box 9506, 2300 RA Leiden, The Netherlands}
\affiliation{$\langle aQa^{L}\rangle$ Applied Quantum Algorithms Leiden, The Netherlands}
\author{Enrique Rico\orcidlink{0000-0003-4414-6821}}
\affiliation{European Organization for Nuclear Research (CERN), Geneva 1211, Switzerland}
\affiliation{EHU Quantum Center and Department of Physical Chemistry, University of the Basque Country UPV/EHU, P.O. Box 644, 48080 Bilbao, Spain}
\affiliation{DIPC - Donostia International Physics Center, Paseo Manuel de Lardizabal 4, 20018 San Sebastián, Spain}
\affiliation{IKERBASQUE, Basque Foundation for Science, Plaza Euskadi 5, 48009 Bilbao, Spain}
\date{\today}

\begin{abstract}
    Simulating the real-time evolution of two-dimensional fermionic systems on qubits requires a fermion-to-qubit mapping compatible with the hardware connectivity. The Jordan--Wigner transformation produces Pauli strings, or fermionic SWAP overheads, that grow with system size, while local fermionic encodings bound the Pauli weight at the cost of additional qubits, a benefit that is lost when the encoded terms do not match the coupling graph and must be routed. Here we show that codesigning the encoding with the device can restore this benefit. We map the Bravyi--Kitaev superfast encoding of the honeycomb lattice onto the heavy-hex connectivity of IBM processors, placing data qubits on the edge sites and using the vertex sites as parity ancillas. We prove that ordering the edges by a proper edge coloring minimizes the maximum Pauli weight of the hopping terms, and construct circuits that implement a second-order Trotter step without SWAP gates, with a two-qubit depth of $36$ independent of system size and a gate count linear in the number of modes. At $62$ modes, this uses $3.6$ times fewer gates and a depth $37$ times smaller than generic routing, and the depth falls below that of Jordan--Wigner fermionic-SWAP networks beyond about $100$ modes. We demonstrate the approach on \texttt{ibm\_boston}, simulating the dynamics of the spinless $t$--$V$ model on $62$ modes with $144$ qubits, in circuits of up to $6\,479$ CZ gates at depth $189$. Because the codesigned circuits are shallow, they retain enough signal for error mitigation, combining dynamical decoupling, Pauli twirling, readout mitigation, and training with fermionic linear optics, to reduce the deviation from tensor-network references by a factor of $6$ to $12$ and recover the dynamics of the sublattice imbalance, the interaction energy, and the particle current. These results show that codesign makes local fermionic encodings practical on current quantum hardware.
\end{abstract}

\maketitle
\begin{figure*}[t]
    \centering
    \includegraphics[width=\textwidth]{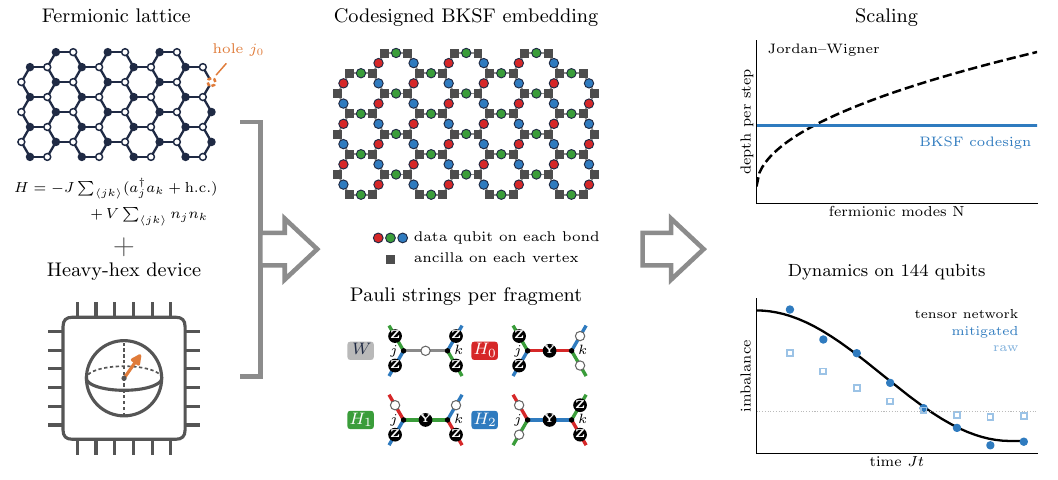}
    \caption{\justifying{\textbf{Codesigned fermionic simulation on heavy-hex hardware.} The $3\times7$ honeycomb $t$--$V$ model (initial CDW state with hole $j_0$) is embedded on the heavy-hex hardware after mapping fermionic modes to qubits with BKSF: data qubits on the bonds, colored by a $3$-edge-coloring, and ancillas on the vertices. Each color defines a Trotter fragment whose Pauli strings have minimal weight. The result is a constant-depth Trotter step and the simulation of the dynamics on $144$ qubits.}}\label{fig:summaryfigure}
\end{figure*}
\section{Introduction}
Real-time dynamics of interacting Dirac fermions in two spatial dimensions is a central challenge for quantum simulation. In high-energy physics, their continuum limit is described by $(2+1)$D field theories of the Gross-Neveu type~\cite{GrossNeveu, Hands1993}, which serve as toy models for dynamical chiral-symmetry breaking in QCD~\cite{DynamicalSymmeryBreaking, GrossNeveuQCDToy}.  In condensed matter, Dirac quasiparticles describe the nodal excitations of $d$-wave superconductors~\cite{Vojta_2000, Balents_1998}, the surface states of topological insulators~\cite{Vafek_2014, TopologicalInsulators}, and the low-energy excitations of graphene~\cite{2DgasGraphene, GraphenePhaseTransition, GrapheneNeto}. Although equilibrium properties of some fermionic models can be studied using sign-problem-free quantum Monte Carlo, this advantage generally does not extend to real-time evolution. Tensor-network methods provide a complementary approach, but their reach is limited by entanglement growth, particularly in two dimensions~\cite{Schuch_2008, OverviewTN}. Quantum processors can implement unitary time evolution directly~\cite{feynmanSimulatingPhysicsComputers, Lloyd_1996}, but realizing this potential requires fermionic encodings and circuits that remain efficient under the connectivity and noise constraints of the hardware.

Local fermionic encodings represent fermionic operators by Pauli strings of bounded weight, but they introduce substantial routing overheads when encoded terms do not match the connectivity of the device. Here we show that this overhead can be removed by codesigning the circuits with the hardware. We consider the Bravyi--Kitaev superfast (BKSF) encoding~\cite{BravyKitaev, BKSF} on coupling maps that contain the subdivision of the fermionic graph, i.e., the graph with an additional vertex on each edge; for the honeycomb lattice, this is the heavy-hex connectivity of IBM Heron r3 processors. Placing the data qubits on the edge vertices and using the lattice vertices as ancillas, we implement every encoded term with nearest-neighbor gates and no routing. We prove that ordering the edges at each vertex by a proper edge coloring minimizes the maximum Pauli weight of the hopping terms, and use the same coloring to schedule the terms in parallel. The resulting second-order Trotter step has a two-qubit depth independent of system size and a gate count linear in the number of modes; compiling the same strings with generic layout and routing algorithms instead gives a depth and gate count that grow with system size, already $37$ and $3.6$ times larger at $62$ modes. Compared with Jordan--Wigner fermionic SWAP networks, the codesigned circuits become shallower beyond about $100$ modes, at the cost of about $2.5$ qubits per mode. Finally, we demonstrate this construction on $144$ qubits of an IBM processor, simulating interacting fermion dynamics on $62$ modes, where error mitigation reduces the deviation from tensor-network references by a factor of $6$ to $12$.

The honeycomb $t$--$V$ model provides a minimal setting for interacting Dirac fermions~\cite{Wang_2014, Herbut_2009, LiQMCFree2dStudies}, connecting condensed-matter physics with relativistic field theories. At half filling, increasing the nearest-neighbor repulsion drives a transition from a Dirac semimetal to a charge-density-wave phase in the chiral-Ising Gross--Neveu--Yukawa universality class~\cite{Wang_2014, Rosa_2001, Hofling_2002, Wang_2026}. Its equilibrium properties are accessible to sign-problem-free quantum Monte Carlo~\cite{huffman_2014, Li_2015, Li_2019}, making real-time evolution a distinct target for quantum simulation. We use its nonequilibrium dynamics to assess the combined performance of the encoding, circuit construction, and error mitigation.

A key obstacle is the mismatch between fermionic locality and hardware connectivity. The Jordan--Wigner transformation~\cite{JordanWigner} is qubit-minimal, but in two dimensions it produces Pauli strings whose weight grows with system size. Fermionic SWAP networks~\cite{Linear_fSWAP} replace these strings with mode permutations, at the cost of a circuit depth that also grows with system size; at the scales of current devices this overhead remains moderate, as shown by recent large-scale simulations of two-dimensional Fermi--Hubbard dynamics~\cite{HubbardEvolutionGoogle, HubbardEvolutionQuantinuum}. Tree-based encodings, such as the Bravyi--Kitaev~\cite{BravyKitaev, NonLocalMappingSets, Seeley_2012} and ternary-tree~\cite{Jiang_2020} transformations, reduce the Pauli weight to $\mathcal O(\log N)$, but in noisy simulations of Fermi--Hubbard dynamics the ternary-tree encoding is outperformed by Jordan--Wigner with optimized fermionic SWAP circuits~\cite{Dyrenkova_2025}. Local fermionic encodings~\cite{VerstraeteCirac, BravyKitaev, GSEs, MajoranaLoop, CompactFermionToQubit, AQMs} instead introduce auxiliary qubits, constrained by stabilizers, and map local fermionic terms to Pauli operators of bounded weight; the stabilizers can also be exploited for error detection or correction~\cite{GSEs, hagge2023errormitigationerrordetection, mitigatingerrorslocalfermionic}. When the encoded terms do not match the device coupling graph, however, routing erodes this locality.

Previous works have adapted fermion-to-qubit mappings to the hardware. Hardware-aware tree-based mappings choose the tree compatibly to match the coupling map to reduce routing~\cite{BonsaiAlgorithm, Williams_de_la_Bastida_2026} and have recently been benchmarked~\cite{EspositoBonsai}; they use no auxiliary qubits, so their Pauli weight still grows with system size. For local encodings, studies have explored mappings tailored to a target connectivity~\cite{chien_2022}, compilation on square-grid processors~\cite{Algaba_2024}, low-depth constructions based on flow sets~\cite{gandon_2026}, routing of translation-invariant circuits~\cite{Kattemolle_2026}, and noisy simulations comparing a local encoding with Jordan--Wigner and ternary-tree encodings, assuming high-degree ancilla connectivity~\cite{Dyrenkova_2025}. Local encodings have also been demonstrated on trapped-ion hardware with all-to-all connectivity~\cite{Nigmatullin_2025}. Our work brings together a local encoding, a circuit construction tailored to heavy-hex connectivity, and an error-mitigated hardware demonstration of two-dimensional interacting fermion dynamics.

We execute circuits containing up to $6\,479$ controlled-$Z$ gates at a two-qubit depth of $189$, including state preparation, on \texttt{ibm\_boston}'s Heron r3 processor. We combine dynamical decoupling, Pauli twirling, readout mitigation, and TFLO, using the classically tractable noninteracting limit as a reference for mitigation. Independent tensor-network calculations of the continuous-time and noiseless Trotterized dynamics allow us to distinguish Trotter error from the remaining discrepancies in the hardware results. Over the simulated interval, $Jt\leq 1$, the mitigated observables recover the relaxation of the initial density imbalance, the buildup of interaction energy, and the transient particle current, with residual deviations from the classical references.

The manuscript is organized as follows. Section~\ref{sec:ModelEncoding} introduces the $t$--$V$ model, the observables and the BKSF encoding. Section~\ref{sec:codesing} presents the codesigned circuits, including the embedding on heavy-hex, the gadget decompositions and the edge-coloring theorem, the Trotter-step structure, the initial-state preparation, and the resource scaling compared with routed BKSF and Jordan--Wigner. Section~\ref{sec:hardware} reports the hardware results, the error mitigation and the classical benchmarks, and Sec.~\ref{sec:conclusions} concludes with a summary and possible future directions.

\section{Model and encodings}\label{sec:ModelEncoding}

\subsection{Hamiltonian and observables}\label{sec:model}
We consider spinless fermions on a lattice, with one fermionic mode per site $j$, described by creation (annihilation) operators $a_j^\dagger$ ($a_j$) satisfying $\{a_j,a_k^\dagger\} = \delta_{jk}$, $\{a_j,a_k\}=0$, with $n_j=a_j^\dagger a_j$, evolving under
\begin{equation}\label{eq:Hamiltonian}
\begin{gathered}
  H = -J\sum_{\langle j,k\rangle}\left(a_j^\dagger a_k + \mathrm{h.c.}\right) + V\sum_{\langle j,k\rangle} n_j n_k ,
\end{gathered}
\end{equation}
where $\langle j,k\rangle$ denotes nearest-neighbor bonds, $J$ is the hopping amplitude, and $V$ is the interaction strength. Throughout, $\hbar=1$, and time is measured in units of $J^{-1}$.

The system consists of a finite $L_1\times L_2$ honeycomb patch of $L_1$ rows of $L_2$ hexagons with open boundary conditions. It is represented by the graph $G_f=(\mathcal V, \mathcal E)$, with one vertex per mode and one edge per bond, so that the number of modes is $N=|\mathcal V|$. The hardware experiment uses a $3\times 7$ patch with $N=62$ modes and $|\mathcal{E}|=82$ bonds. The lattice is bipartite with sublattices $A$ and $B$, and we set $\varepsilon_j=\pm1$ for $j\in A\ (B)$. 

Since the Hamiltonian conserves the particle number $\hat N =\sum_{j}n_j$, it also conserves the fermionic parity $(-1)^{\hat{N}}$. This is relevant for the encoding of Sec.~\ref{sec:LocalEncodings}, which represents only the even-parity sector, a restriction that constrains the choice of the initial state but not the dynamics. 

We study the relaxation of charge order after a quench. The initial state is the charge-density-wave (CDW) configuration with sublattice $A$ occupied and $B$ empty, except for one hole at site $j_0\in A$ marked in Fig.~\ref{fig:summaryfigure},
\begin{equation}\label{eq:psi0}
  |\psi_0\rangle=\prod_{j\in A\setminus\{j_0\}}a_j^\dagger|0\rangle,
\end{equation}
with $N/2-1=30$ particles. The hole is required by the encoding: since $N/2=31$ is odd, the half-filled CDW state lies in the odd-parity sector, which BKSF does not represent. The state $|\psi_0\rangle$ is a ground state of the classical limit $J=0$ and maximizes the CDW order at this particle number. From $t=0$, the state evolves under Eq.~\eqref{eq:Hamiltonian} at $V=J=1$, on the semimetal side of the phase transition at $V_c\approx1.36\,J$~\cite{Wang_2014}, where this order is expected to relax. 

We characterize this relaxation by three observables. The sublattice imbalance
\begin{equation}\label{eq:Imbalance}
    I(t)=\frac{2}{N}\sum_j \varepsilon_j\,\langle n_j\rangle (t),
\end{equation}
is the CDW order parameter, which in the continuum description corresponds to the chiral condensate of the Gross--Neveu--Yukawa theory~\cite{Herbut_2009} (App.~\ref{app:dispersion}). It is maximal, $I(0)=1-2/N$, in the initial state, with the hole contributing a $-2/N$ correction. The interaction energy 
\begin{equation}\label{eq:InteractionEnergy}
     E_V(t)= V\sum_{\langle j, k\rangle}\langle n_jn_k\rangle(t),
\end{equation}
measures the redistribution of energy. Since $|\psi_0\rangle$ has zero kinetic and interaction energy and $H$ is conserved, $E_V(t)=-\langle H_J\rangle(t)$ up to Trotter errors, where $H_J$ is the hopping term of Eq.~\eqref{eq:Hamiltonian}. The particle current from sublattice $A$ to sublattice $B$
\begin{equation}\label{eq:Current}
     \mathcal{J}(t)= iJ\sum_{\langle j,k\rangle}\langle a_k^\dagger a_j - a_j^\dagger a_k\rangle(t),
     \qquad j\in A,\ k\in B,
\end{equation}
is the transport that drives the relaxation through the continuity equation $dI/dt=-(4/N)\mathcal J$. In the encoding, $I$ and $E_V$ are diagonal in the computational basis, while $\mathcal J$ requires the edge operators of Eq.~\eqref{eq:BKSFcurrent}, so the observables test both diagonal and off-diagonal encoded operators.

When $V=0$, the Hamiltonian is quadratic, so the evolution maps Gaussian initial states, including Fock states, to Gaussian states, and it can be classically computed in polynomial time from the $N\times N$ single-particle correlation matrix. We use this limit for error mitigation (Sec.~\ref{sec:EM}). For $V\neq0$ no efficient classical algorithm is known in general. However, we consider evolution for $Jt\leq 1$, where the entanglement generated from the product state $|\psi_0\rangle$ remains low enough for tensor-network methods to converge (Sec.~\ref{sec:TensorNetworks}). This time window is also set by the hardware since, with Trotter steps of at most $\delta t_\text{max}=0.25$, $Jt=1$ requires $r=4$ steps, at which the raw signal already approaches its depolarized value and the residual bias of error mitigation is largest (Sec.~\ref{sec:Results}). Longer times would require either deeper circuits or larger Trotter errors. Within this window, the classical references separate the Trotter error, the hardware noise and the bias of error mitigation, allowing us to validate the encoded circuits at a scale beyond exact diagonalization.

\subsection{Fermion-to-qubit mappings}
Simulating fermionic dynamics on a quantum computer often requires a fermion-to-qubit mapping, i.e., a qubit representation of the fermionic operators that preserves the non-local fermionic algebra. These mappings fall into two classes. In the first, which includes Jordan--Wigner~\cite{JordanWigner}, Bravyi--Kitaev~\cite{BravyKitaev, NonLocalMappingSets} and the Bonsai algorithm~\cite{BonsaiAlgorithm},  the Hilbert space is that of $N$ qubits and the non-locality is carried by the Pauli strings. In Jordan--Wigner, for instance, hopping terms between neighboring rows of an $L\times L$ patch have weight $\mathcal O(L)\sim\mathcal O(\sqrt N)$, but they can be made local with fermionic SWAP (fSWAP) networks~\cite{Linear_fSWAP}, at the cost of a Trotter step depth that grows as $\mathcal O(\sqrt N)$ (App.~\ref{app:fSWAPimplementation}). In the second class, called local fermionic encodings in Ref.~\cite{CompactFermionToQubit}, fermionic operators are mapped to Pauli strings of constant weight, and the non-locality is encoded in an enlarged Hilbert space. Various examples of local fermionic encodings~\cite{VerstraeteCirac,BravyKitaev, GSEs, MajoranaLoop, CompactFermionToQubit, AQMs} are compared in~\cite[Table I]{CompactFermionToQubit}.

\subsubsection{Bravyi--Kitaev Superfast encoding}\label{sec:LocalEncodings}

In this work, we focus on the Bravyi--Kitaev superfast (BKSF) encoding introduced in~\cite{BravyKitaev}, which maps the even-parity sector of a fermionic system defined on a graph $G_f=(\mathcal V, \mathcal E)$ to qubit operators of constant Pauli weight $\mathcal{O}(\Delta)$, where $\Delta$ is the maximum vertex degree of $G_f$.

We define the edge and vertex operators $A_{jk}$ and $B_j$ in terms of Majorana modes~\cite{MajoranaModes}, $\gamma_{j}=a_j+a_j^\dagger$ and $\bar\gamma_{j}=-i(a_j-a_j^\dagger)$, as
\begin{equation}
    \begin{split}
    A_{jk} &= -i\gamma_j\gamma_k \quad \text{for every edge } (j,k)\in \mathcal E,\\
    B_j &= -i\gamma_j\bar\gamma_j \quad \text{for every vertex } j\in \mathcal V,
    \end{split}
\end{equation}
which generate the parity-preserving fermionic algebra and satisfy the relations in Eq.~(22) of Ref.~\cite{BKSF}. The even sector is defined by $\prod_{j\in \mathcal V} B_j = \mathbb{I}$. The Hamiltonian terms and the observables are expressed as
\begin{subequations}\label{eq:BKSFmappedAB}
\begin{align}
    n_j &= \frac{1}{2}\left(\mathbb{I}-B_j\right), \label{eq:BKSFnumber}\\
    n_jn_k &= \frac{1}{4}\left(\mathbb{I}-B_j-B_k+B_jB_k\right), \label{eq:BKSFdensity}\\
    a_j^\dagger a_k + a_k^\dagger a_j &= -\frac{i}{2}\left(A_{jk}B_k + B_jA_{jk}\right), \label{eq:BKSFhopping}\\
    a_j^\dagger a_k - a_k^\dagger a_j &= \frac{i}{2}\left(A_{jk} - A_{jk}B_jB_k\right). \label{eq:BKSFcurrent}
\end{align}
\end{subequations}

The encoding places a qubit on each edge of $G_f$, assigns an orientation $s_{jk}=-s_{kj}=\pm1$ of every edge $(j, k)\in \mathcal{E}$ and a local ordering $p_j(e)\in\{0,\ldots,\Delta-1\}$ of the $d_j\leq \Delta$ edges incident to each vertex $j$. Denoting by $\sigma^\alpha_{jk}=\sigma^\alpha_{kj}$ the Pauli operator acting on edge $(j,k)$, the edge and vertex operators mapped to qubit operators are 
\begin{equation}\label{eq:BKSFoperators}
    \begin{gathered}
    \tilde B_j = \prod_{k:(j,k)\in \mathcal E}\sigma^z_{jk},\\
    \tilde A_{jk} = s_{jk}\,\sigma^x_{jk} \prod_{l:\,p_j(j,l)<p_j(j,k)}\sigma^z_{jl} \prod_{s:\,p_k(k,s)<p_k(k,j)}\sigma^z_{ks},
    \end{gathered}
\end{equation}
so $\tilde B_j$ has weight $d_j$ and $\tilde A_{jk}$ has weight at most $d_j+d_k-1\le 2\Delta-1$. The local ordering is the degree of freedom that sets the actual weight, and we choose it optimally in Sec.~\ref{sec:GadgetDecomposition}.

These operators reproduce all the algebraic relations of $A_{jk}$ and $B_j$~\cite{BKSF}, except for the loop relation $i^n A_{j_0j_1}\cdots A_{j_{n-1}j_0}=\mathbb{I}$ for every closed path $L=(j_0,\ldots,j_{n-1}, j_0)$ on $G_f$. Each closed path $L$ therefore defines a stabilizer
\begin{equation}\label{eq:Stabilizer}
    S_L = i^n\tilde A_{j_0j_1}\tilde A_{j_1j_2}\cdots\tilde A_{j_{n-1}j_0},
\end{equation}
and the physical states live in the codespace $\mathcal{L}$ defined as the common $+1$ eigenspace of the $S_L$, with $L$ spanning a cycle basis $\mathcal C$ of the graph. The stabilizers commute with all $\tilde A_{jk}$ and $\tilde B_j$, so the encoded dynamics preserves $\mathcal L$. For connected graphs, the number of independent cycles is $|\mathcal C|=|\mathcal E|-|\mathcal V|+1$, hence the dimension of the codespace is $\dim\mathcal L = 2^{|\mathcal E|-|\mathcal C|}=2^{|\mathcal V|-1}$, corresponding to the dimension of the fermionic even-parity sector.

\section{Circuit codesign}\label{sec:codesing}
\begin{figure*}[t]
    \centering
    \includegraphics[]{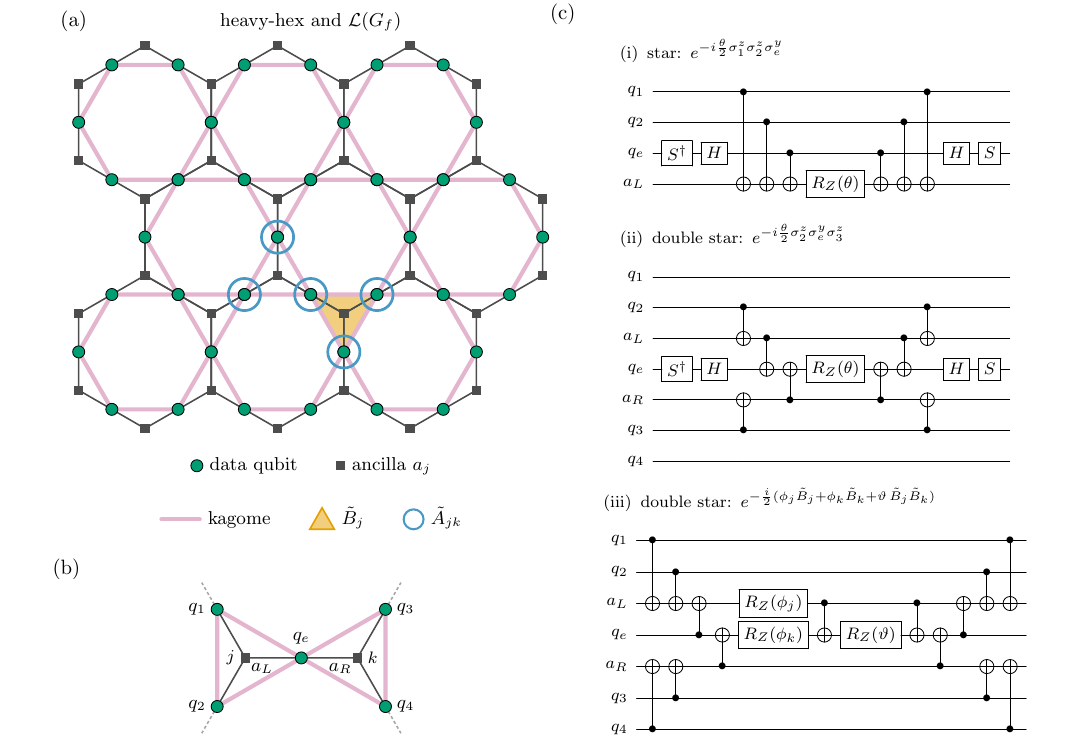}
    \caption{\justifying{\textbf{Embedding of BKSF on heavy-hex and gadget circuits.} (a) Heavy-hex coupling map (black) and line graph $\mathcal L(G_f)$ of the honeycomb lattice (pink). Data qubits (green circles) sit on the degree-$2$ sites, one per edge of $G_f$, and ancillas (black squares) on the degree-$3$ sites, one per vertex. Highlighted are the support of $\tilde B_j$ (yellow triangle) and the largest possible support of $\tilde A_{jk}$ for an arbitrary local ordering (blue circles). (b) Neighborhood of the bond $e=(j,k)$: data qubit $q_e$, ancillas $a_L$ and $a_R$ of $j$ and $k$, and legs $q_1,q_2$ ($q_3,q_4$) at $j$ ($k$). Every rotation on this bond acts on a subset of these data qubits and uses $a_L$ and/or $a_R$ as parity accumulators. (c) Gadget circuits, with $\sigma_l\equiv\sigma_{q_l}$: (i) star, for a one-sided hopping string; (ii) double star with $q_e$ in the support, for a two-sided hopping string; (iii) double star with $q_e$ outside the support, for the density--density term including both vertex rotations (Sec.~\ref{sec:GadgetDecomposition}).}}\label{fig:BKSF_graph_codesign}
\end{figure*}
    
\subsection{Embedding on heavy-hex}
BKSF assigns one qubit to each edge of the fermionic graph $G_f$, and every Pauli string of the encoded Hamiltonian acts on edges that share a vertex. Therefore, locality is defined with respect to a specific connectivity, and the qubit graph that contains the connected support of each term is the line graph $\mathcal L(G_f)$~\cite{LineGraph}. For the honeycomb lattice, which has vertex degree $3$, $\mathcal{L}(G_f)$ is a kagome lattice, which has maximum degree $4$ and contains one triangle for each vertex in $G_f$. The heavy-hex coupling map~\cite{Heavy-hex} of IBM devices has degrees $2$ and $3$ and no triangles, so $\mathcal L(G_f)$ cannot be embedded in it, Fig.~\ref{fig:BKSF_graph_codesign}a. A generic compilation must then route the strings with SWAP gates, which breaks the parallel structure of the Trotter step and makes its depth grow with system size (Sec.~\ref{sec:resourcescaling}). On real hardware with limited connectivity, the cost of a local encoding is set by both the mismatch of the coupling map and $\mathcal{L}(G_f)$ and the Pauli weight.

We avoid routing by designing the qubit layout, the gate decompositions and the term scheduling together for this coupling map, a principle known as quantum codesign~\cite{codesign}. The key observation is that the heavy-hex lattice is the honeycomb lattice $G_f$ with degree-2 qubits inserted on each edge; these degree-2 qubits are in one-to-one correspondence with the BKSF qubits, while the degree-3 qubits correspond to the vertices of $G_f$, Fig.~\ref{fig:BKSF_graph_codesign}a. BKSF Pauli strings are placed on the degree-2 qubits (data qubits), and  degree-3 qubits are added to the support of each term as ancilla qubits. This makes every rotation from the Hamiltonian in Eq.~\eqref{eq:Hamiltonian} implementable without SWAP gates and with nearest-neighbor gates only. Relative to Jordan--Wigner, the encoding uses $|\mathcal E|+|\mathcal V|$ qubits instead of $|\mathcal V|$ while achieving a constant-depth Trotter step. 

\subsection{Gadget decompositions and edge ordering}\label{sec:GadgetDecomposition}
Given the embedding, we construct the circuits that implement the exponential of each encoded term. We label the qubits around a bond $e=(j,k)$ as in Fig.~\ref{fig:BKSF_graph_codesign}b: the data qubit on the bond is $q_e$, the ancillas of $j$ and $k$ are $a_L$ and $a_R$, and the data qubits on the other edges incident to $j$ ($k$), the legs, are $q_1,q_2$ ($q_3,q_4$). By Eq.~\eqref{eq:BKSFmappedAB}, the encoded Hamiltonian contains three types of terms: the vertex terms $\tilde B_j=\sigma^z_{q_1}\sigma^z_{q_2}\sigma^z_{q_e}$ and the interaction terms $\tilde B_j\tilde B_k=\sigma^z_{q_1}\sigma^z_{q_2}\sigma^z_{q_3}\sigma^z_{q_4}$, fixed by the geometry, and the hopping strings $\tilde B_j\tilde A_{jk}$ and $\tilde A_{jk}\tilde B_k$, which act as $\sigma^y$ on $q_e$ and as $\sigma^z$ on a subset of the legs that depends on the local ordering $p_j(e)$, Eq.~\eqref{eq:BKSFoperators}. The ordering that minimizes their weight is given by the following theorem, proved in App.~\ref{app:ProofOptimalOrdering}.
\begin{theorem}\label{th:MinimumPauliWeightOrdering}
    Let $G_f=(\mathcal V, \mathcal{E})$ be a $\Delta$-regular simple graph, and let the local ordering at each vertex $j$ be given by distinct labels $p_j(e)\in\{0,\ldots, \Delta-1\}$ of its incident edges. For $e=(j,k)$, let $w(e)$ be the larger Pauli weight of $\tilde B_j\tilde A_{jk}$ and $\tilde A_{jk}\tilde B_k$. For any local ordering, $w(e)=\Delta+|p_j(e)-p_k(e)|$, hence 
    \begin{equation*}
        \Delta\le w^*:=\max_e w(e)\le 2\Delta-1,
    \end{equation*}
    with $w^*=\Delta$ if and only if the ordering is induced by a proper $\Delta$-edge-coloring $c$ of $G_f$, i.e., $p_j(e)=c(e)$.
\end{theorem}
A finite patch is not regular, since boundary vertices have degree $2$, but an ordering induced by a proper $\Delta$-edge-coloring still gives $w^*=3$ (App.~\ref{app:ProofOptimalOrdering}, Corollary~\ref{cor:boundaryordering}). The honeycomb lattice is bipartite, so a $3$-edge-coloring exists~\cite{KonigTheorem} and can be computed efficiently~\cite{GraphTheory}. Ordering the edges at every vertex by colors, $p_j(e) = c(e)$ with $c(e)\in\{0,1,2\}$, gives
\begin{equation}\label{eq:ColouredHopping}
\begin{aligned}
    \tilde B_j\tilde A_{jk} &\propto \sigma^y_{q_e} \prod_{l\ni j:c(l)>c(e)}\sigma^z_l\prod_{l\ni k: c(l)<c(e)}\sigma^z_l,\\
    \tilde A_{jk}\tilde B_k &\propto \sigma^y_{q_e}\prod_{l\ni j: c(l)<c(e)}\sigma^z_l\prod_{l\ni k:c(l)>c(e)}\sigma^z_l.
\end{aligned}
\end{equation}
On bonds with $c(e)\in \{0, 2\}$, both strings are one-sided, with each acting on $q_e$ and on the two legs of a single endpoint. On bonds with $c(e)=1$, both strings are two-sided with one leg at each endpoint, App.~\ref{app:gadgets}.

Every rotation follows the same pattern. If the string contains $\sigma^y_{q_e}$, a basis change $HS^\dagger$ maps it to $\sigma^z_{q_e}$. The parity of the support is then computed into a single qubit with CNOTs along a tree through the ancillas, rotated with $R_z(\theta)$, and uncomputed.  The tree takes one of two shapes, which define two primitives, Fig.~\ref{fig:BKSF_graph_codesign}c. In the \emph{star}, circuit (i), every qubit of the support is a neighbor of one ancilla, which collects their parity and is rotated; a support of $m$ qubits costs $2m$ CNOTs. The star implements the one-sided hopping strings ($m=3$). In the \emph{double star},  $a_L$ and $a_R$ collect in parallel the parity of the legs on their side and are fed into $q_e$, which is rotated. It comes in two variants, depending on whether $q_e$ is in the support. For the two-sided hopping, circuit (ii), $q_e$ is in the support and its own parity enters the rotation directly, with $8$ CNOTs. For $\tilde B_j\tilde B_k$, circuit (iii), $q_e$ is not in the support, and $a_L$ also collects $q_e$ so that it cancels in the feed. The intermediate parities on $a_L$ and $q_e$ are then those of $\tilde B_j$ and $\tilde B_k$, so a single circuit with $14$ CNOTs implements the full density--density term of Eq.~\eqref{eq:BKSFdensity}, including both vertex rotations. Additional implementation details can be found in App.~\ref{app:gadgets}.

\subsection{Trotter-step structure}\label{sec:TrotterStructure}
The exact time evolution operator up to time $t$ is approximated via $r$ repetitions of the symmetric second-order product formula (Strang splitting)~\cite{Trotter, Suzuki, linlinLectureNotes} $S_2(\delta t)$, with $\delta t=t/r$. The Hamiltonian is split into four fragments, $\tilde H=W+H_0+H_1+H_2$, where $W$ contains all the diagonal terms, $\tilde B_j$ and $\tilde B_j\tilde B_k$, and $H_c$ contains the hopping strings of the bonds of color $c$. The terms within each fragment commute. This is immediate for $W$, while for $H_c$, strings on bonds of the same color overlap only on external legs, where they both act as either $\sigma^z$ or the identity; two strings on the same bond commute by construction. Therefore, each fragment's exponential factorizes exactly into one of the gadgets of Sec.~\ref{sec:GadgetDecomposition}. 

Each step consists of a forward pass over the fragments with time-step $\delta t/2$, followed by a backward pass in the reverse order. Since the step is a palindrome, the two central factors merge into a single exponential:
\begin{equation}\label{eq:TrotterStepFragments}
    \begin{gathered}
    S_2(\delta t)=
    e^{-i\frac{\delta t}{2}H_1}\,
    e^{-i\frac{\delta t}{2}H_2}\,
    e^{-i\frac{\delta t}{2}H_0}\,
    e^{-i\delta t W}\\
    e^{-i\frac{\delta t}{2}H_0}\,
    e^{-i\frac{\delta t}{2}H_2}\,
    e^{-i\frac{\delta t}{2}H_1}.
    \end{gathered}
\end{equation}
Likewise, the outer factors of consecutive steps merge, so the central and outer fragments are executed once per step, while the other two are executed twice.

On the codespace, $S_2(\delta t)^r$ approximates the exact evolution with error $\mathcal{O}\left( t^3/r^2\right)$~\cite{ChildsTrotterError}. The prefactor depends on the choice and order of the fragments, but not on the order of the terms within a fragment. The order in Eq.~\eqref{eq:TrotterStepFragments} minimizes the two-qubit depth by placing the deepest fragment, $W$, in the center, and the second deepest, $H_1$, at the boundary between steps. The gadgets from Sec.~\ref{sec:GadgetDecomposition} are combined rather than executed independently, as described in App.~\ref{app:codesgnimplementation}. The first Trotter step then has a two-qubit depth of $47$ ($46$) for an even (odd) number of columns $L_2$, and every further step has a depth of $36$, independent of the system size.

\subsection{Initial state preparation}\label{sec:initialstatepreparation}
We evolve a Fock state. In BKSF, its occupations are fixed by a computational basis state of the data qubits, which is prepared with single-qubit $\sigma^x$ gates; the projection onto the codespace then requires two-qubit gates. The occupation of mode $k$ is encoded in the qubits on the edges incident to vertex $k$. From Eqs.~\eqref{eq:BKSFnumber} and~\eqref{eq:BKSFoperators}, on a computational basis state
\begin{equation*}
    n_k = \sum_{j:(j,k)\in \mathcal E}b_{jk} \bmod2
\end{equation*}
where $b_{jk}\in\{0,1\}$ is the value of the qubit on edge $(j,k)$. 

Let $x\in \mathbb{F}_2^{|\mathcal V|}$ be the target mode-occupation vector and $\partial \in \mathbb{F}_2^{|\mathcal V|\times |\mathcal E|}$ be the vertex-edge incidence matrix of $G_f$. A product state  $|b\rangle$, with $b\in\mathbb F_2^{|\mathcal E|}$,
is an eigenstate of all $\tilde B_k$ with the required eigenvalues if and only if
\begin{equation}\label{eq:incidence_system}
    \partial b=x.
\end{equation}
Since every edge is incident to two vertices, $\sum_k (\partial b)_k = 0 \bmod 2$ and Eq.~\eqref{eq:incidence_system} requires $\sum_k x_k = 0 \bmod 2$, which is the statement that BKSF encodes only the even-parity sector. Therefore, a solution can be obtained by Gaussian elimination over $\mathbb F_2$ and the state is prepared by applying $\sigma^x$ to the qubits with $b_{jk}=1$.

The state $|b\rangle$ has the correct occupations but does not lie in the codespace: every stabilizer $S_L$, Eq.~\eqref{eq:Stabilizer}, acts as $\sigma^x$ or $\sigma^y$ on the edges of the cycle $L$, so $\langle b|S_L|b\rangle=0$. Since the $S_L$ commute with each other and with all $\tilde B_k$, projecting $|b\rangle$ onto the codespace preserves the occupations. The result is the unique encoded Fock state~\cite{BKSF}
\begin{equation}\label{eq:codestate}
    |\tilde \psi_0\rangle = 2^{-|\mathcal C|/2}
    \prod_{L\in \mathcal C} (1+S_L)\, |b\rangle,
\end{equation}
where $\mathcal C$ is a cycle basis of the fermionic graph and $|\mathcal C|$ is the number of independent stabilizers. We prepare it with the standard unitary Clifford circuit for stabilizer codes~\cite{gottesmanStabilizerCodesQuantum1997, StabCliffordFanOut}, written as Pauli rotations. For each face, we pick a pivot data qubit $p_L$ with $\{\sigma^z_{p_L},S_L\}=0$. If $\sigma^z_{p_L}|b\rangle = z_{L}|b\rangle$, then
\begin{equation}\label{eq:projection_rotation}
    e^{-z_L \frac{\pi}{4} \sigma^z_{p_L} S_L}|b\rangle= \frac{1+S_L}{\sqrt 2}|b \rangle,
\end{equation}
a single Pauli rotation that we implement with a CNOT ladder onto the pivot. Since all $p_L$ must retain their known $z_L$ until the rotation associated with $S_L$, we apply Eq.~\eqref{eq:projection_rotation} from the bulk toward the boundaries~\cite{Satzinger_2021}. The depth therefore grows linearly with the distance of the innermost face from the boundary, i.e., as $\mathcal{O}(\min(L_1,L_2))$. Measuring the $S_L$ and applying a conditional correction would achieve constant depth, but it requires mid-circuit measurements that are slow on superconducting hardware; at our scale, the unitary preparation is the cheapest option. On the $3\times 7$ lattice the full state preparation with codespace projection requires $467$ two-qubit gates over $36$ two-qubit layers.

\subsection{Resource scaling}\label{sec:resourcescaling}
\begin{figure*}[t]
    \centering
    \includegraphics[width=\linewidth]{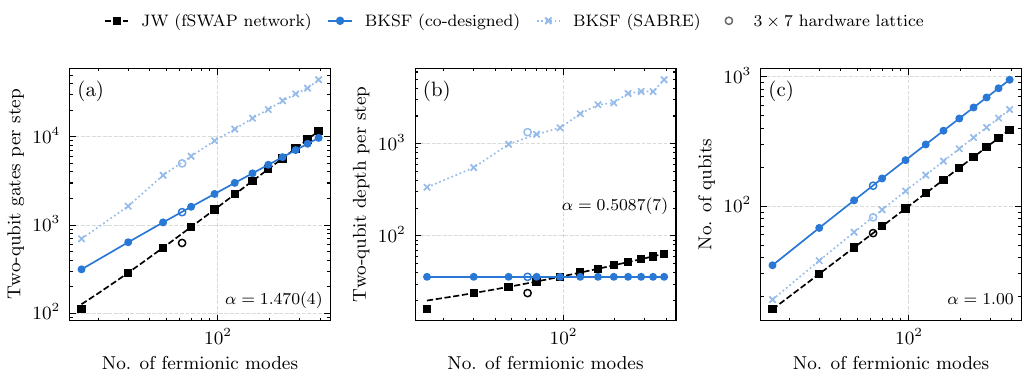}
    \caption{\justifying{\textbf{Marginal cost of a Trotter step with JW and BKSF.} Number of two-qubit gates (a), two-qubit depth (b), and number of qubits, including ancillas (c), per second-order Trotter step $S_2$ of the Hamiltonian of Eq.~\eqref{eq:Hamiltonian}, on $L\times L$ honeycomb patches with $L$ ranging from $2$ to $13$. All circuits are compiled to the non-fractional native gate set of \texttt{ibm\_boston} on a heavy-hex coupling map of unbounded size. The BKSF rotations are implemented either with the codesigned circuits of Secs.~\ref{sec:GadgetDecomposition} and~\ref{sec:TrotterStructure} (blue, solid), which require no routing, or by Qiskit synthesis with SABRE layout and routing (light blue, dotted). Jordan--Wigner (black) uses the fSWAP network of App.~\ref{app:fSWAPimplementation}, and its gate count and depth are fitted with  $aN^{\alpha}+b$. The empty circles mark the $3\times 7$ lattice of the hardware experiments of Sec.~\ref{sec:hardware}.} }
    \label{fig:gatecounts}
\end{figure*}

We investigate how the quantum resources of a single second-order Trotter step $S_2$, namely the number of two-qubit gates, the two-qubit depth and the number of qubits, scale with the number of fermionic modes $N$. All circuits are transpiled on the heavy-hex coupling map of IBM processors, with the non-fractional native gate set of \texttt{ibm\_boston}: controlled-$Z$, virtual $R_z$, $\sqrt{X}$, and $X$. Since the first step of an evolution contains contributions that do not repeat, we report the marginal cost $(C_3-C_1)/2$, where $C_r$ is the cost of $r$ Trotter steps. All circuits use the second-order product formula of Eq.~\eqref{eq:TrotterStepFragments} and are transpiled at optimization level $3$, with different layout and routing strategies, on $L\times L$ honeycomb patches with open boundary conditions, from $L=2$ to $L=13$.

We compare the codesigned BKSF circuits with two baselines. The first implements the same Pauli strings, fragments and fragment order as the codesigned circuits, and differs from them only in the layout, the routing and the synthesis of the rotations. The rotations are synthesized by Qiskit without ancillas and without chaining, and the layout and routing are obtained with the LightSABRE algorithm~\cite{SABRE, LightSABRE}. The fragments are not merged by hand, and the scheduling within each fragment is left to the transpiler, which is run $5$ times with different seeds, each with $20$ layouts and $20$ routing trials; we report the run with the smallest two-qubit depth. Since both BKSF circuits implement the same product formula, they have the same Trotter error, and the gap between them measures the gain from codesign alone.

The second baseline is the Jordan--Wigner encoding compiled with fSWAP networks~\cite{Linear_fSWAP}. Under the Jordan--Wigner mapping, qubit $q_j$ stores the occupancy of mode $j$, and swapping two neighboring modes requires a sign $-1$ when both modes are occupied, which is implemented by the fSWAP gate, equivalent to $2$ CNOTs. Instead of realizing the long $\sigma^z$ string between two distant modes, layers of fSWAP gates permute the modes so that every hopping term becomes local at least once per step. The details of the network can be found in App.~\ref{app:fSWAPimplementation}. The circuits implement the symmetric second-order product formula with a different partition of the Hamiltonian from BKSF: each hopping term is applied as soon as the swap network makes its modes adjacent, since the BKSF partition would add additional swap layers. Therefore, the Trotter errors at equal $\delta t$ differ in their constant prefactor, and the comparison concerns the cost of a step rather than the cost at equal accuracy. The two-qubit gate count and two-qubit depth are fitted with $y=a\,N^{\alpha}+b$ and the quoted uncertainties are $1\sigma$ uncertainties of $\alpha$ from the fit covariance.

The two-qubit depth of the codesigned BKSF circuits is constant, $36$ layers per step for all sizes, while that of Jordan--Wigner grows as $N^{0.5087(7)}$ and exceeds the BKSF depth beyond approximately $100$ modes, Fig.~\ref{fig:gatecounts}b. This agrees with the $\sqrt N$ scaling of swap networks on a two-dimensional lattice~\cite{Linear_fSWAP}, since on an $L\times L$ honeycomb lattice with sites ordered in chains the vertical bonds connect modes up to $2L+2$ positions apart, and $L\simeq\sqrt{N/2}$, so the number of layers is $\mathcal O(\sqrt N)$. The two-qubit gate count of the codesigned BKSF circuits grows linearly in the number of modes, with about $17$ CZ gates per bond at each step, while for Jordan--Wigner it grows as $N^{1.470(4)}$, Fig.~\ref{fig:gatecounts}a. Each fSWAP layer acts on up to $N/2$ pairs, so the network contains $\mathcal O(N^{3/2})$ fSWAPs. Both quantities grow with system size also for the SABRE-routed BKSF circuits, reaching $3.6$ times more gates and a $37$ times larger depth than the codesigned circuits at the size of the hardware lattice. This shows that the structure of the terms must be matched to the connectivity of the device to realize the locality of the encoding. Finally, the number of qubits, Fig.~\ref{fig:gatecounts}c, is fixed by construction to be $N$ for Jordan--Wigner, which is qubit-minimal, $|\mathcal E|$ for SABRE-routed BKSF, which uses one qubit per edge, and $|\mathcal V|+|\mathcal E|\approx 2.5\,N$ for the codesigned circuits, which add one ancilla per vertex to the data qubits.

\section{Hardware experiment}\label{sec:hardware}

\subsection{Results}\label{sec:Results}
\begin{figure*}[t]
    \centering
    \includegraphics[width=\linewidth]{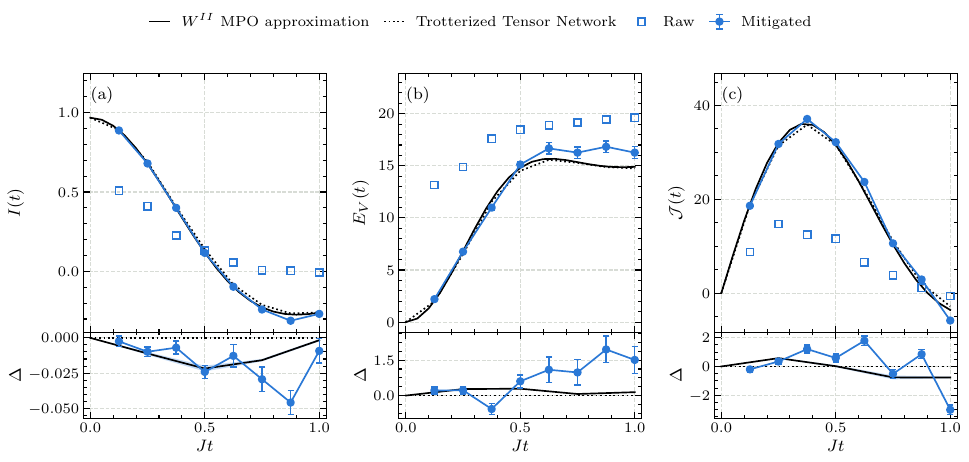}
    \caption{\justifying{\textbf{Time evolution on hardware.} Time evolution of the imbalance (Eq.~\eqref{eq:Imbalance}) (a) interaction energy (Eq.~\eqref{eq:InteractionEnergy}) (b) and current (Eq.~\eqref{eq:Current}) (c) of the $t$--$V$ model on a $3\times 7$ honeycomb lattice. The plots show the mitigated results using DD, TREX, twirling and TFLO compared with the exact tensor network evolution (black, continuous), the raw results coming from hardware (blue squares) and the noiseless Trotter evolution (black, dotted). The lower panel shows the deviation $\Delta_O$ from the Trotterized reference of the mitigated data (blue) and of the continuous-time reference (black). The Trotter reference is computed with $\chi_\text{max}= 2048$; truncation errors are smaller than the line width. Errors on the mitigated values are computed via numerical bootstrap over the $128$ twirling randomizations.}}
    \label{fig:hardwareevolution}
\end{figure*}
Figure~\ref{fig:hardwareevolution} shows the real-time evolution of the $t$--$V$ model in Eq.~\eqref{eq:Hamiltonian} with $J=V=1$ on the $62$-mode $3\times 7$ honeycomb patch of Fig.~\ref{fig:summaryfigure}. We measure the imbalance, the interaction energy and the current defined in Sec.~\ref{sec:model}. The circuits are executed on \texttt{ibm\_boston} with $10\,240$ shots, distributed over $128$ twirling randomizations, and use $144$ qubits of the $156$ available on the device, $82$ data qubits required by BKSF and $62$ ancillas from the codesign. We mitigate the data with dynamical decoupling, Pauli twirling, TREX and TFLO, as described in Sec.~\ref{sec:EM}.

At each time $t$, we apply $r(t)=\lceil t/\delta t_\text{max}\rceil$ Trotter steps, for a fixed maximum time-step of $\delta t_\text{max}=0.25$. The cost of each circuit depends only on $r(t)$, the deepest circuit contains $6\,479$ CZ gates at two-qubit depth $189$, of which $467$ gates and $36$ layers belong to the codespace projection. Occupations and density--density correlators are read from a single $Z$-basis setting,  while the current requires three settings, one per bond color, each measuring $\sigma^x$ on the data qubits of that color and $\sigma^z$ on the others. The corresponding Jordan–Wigner circuit needs no projection and contains $2\ 589$ CZ gates at depth $99$, $2.5$ times fewer gates and about half the depth of the BKSF circuit.

The hardware data are compared with the continuous-time and Trotterized tensor-network references of Sec.~\ref{sec:TensorNetworks}, whose difference is the Trotter error of the executed schedule. Since the Trotterized reference implements the fermionic image of the circuits executed on the hardware, the deviation $\Delta_O(t)=O(t)-O_\mathrm{Trot}(t)$ of the mitigated data, shown in the lower panels of Fig.~\ref{fig:hardwareevolution}, results from hardware noise and from the bias of the error mitigation. On average, $|\Delta_O|$ is comparable to the Trotter error for $I$, and about two and four times larger for $\mathcal J$ and $E_V$, respectively.

The raw data are strongly damped: already at $r=1$, $I$ and $\mathcal J$ retain only $57\%$ and $47\%$ of their ideal values, and $E_V$ about $40\%$ of its distance from the depolarized value. At late times the raw data approach the values of the fully depolarized state, $I,\mathcal J\to0$ and $E_V\to V|\mathcal E|/4=20.5$. After mitigation, the data follow the Trotterized reference over the whole evolution. To compare observables, we use the normalized time-averaged deviation
\begin{equation}\label{eq:deltaO}
  \delta_O=\frac{\sum_t |\Delta_O(t)|}
               {\sum_t |O_\mathrm{Trot}(t)|},
\end{equation}
where the sums run over the evolution times $t>0$. $\delta_O$ drops from $0.59$, $0.49$ and $0.62$ for the raw data to $0.05$, $0.08$ and $0.05$ after full mitigation for $I$, $E_V$ and $\mathcal J$. The deviations are largest for all three observables at the deepest circuits, $r=4$, where they reach $5.4\sigma$ ($I$), $3.5\sigma$ ($E_V$) and $9.0\sigma$ ($\mathcal J$). They are attributed to a bias of TFLO, whose noise model in Eq.~\eqref{eq:TFLOCalibration} becomes less accurate at longer times, where the circuit is deeper, and as the raw signal approaches its depolarized value, and which the statistical error bars do not capture.

\subsection{Error mitigation and statistics}\label{sec:EM}
\begin{figure}
    \centering
    \includegraphics[width=\linewidth]{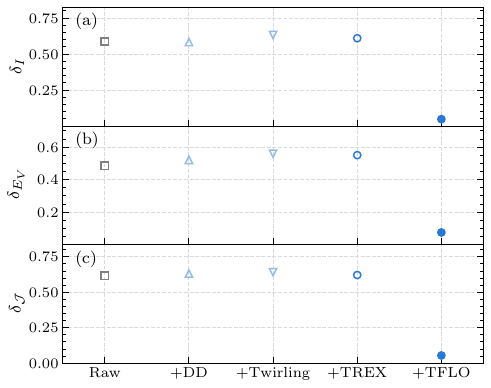}
    \caption{\justifying{\textbf{Contribution of each mitigation layer.} Normalized time-averaged deviation $\delta_O$, Eq.~\eqref{eq:deltaO}, from the Trotterized reference for the imbalance (a), the interaction energy (b) and the current (c). From left to right, the mitigation techniques are added cumulatively to the raw data: dynamical decoupling (DD), Pauli twirling, TREX readout mitigation and TFLO. Only TFLO reduces $\delta_O$ substantially, by about an order of magnitude. 
    }}
    \label{fig:ErrorMitigation}
\end{figure}

The hardware data are mitigated by combining dynamical decoupling~\cite{dynamicaldecoupling, DD_review}, Pauli twirling~\cite{PauliTwirling}, readout mitigation with TREX~\cite{TREX}, and training with fermionic linear optics (TFLO)~\cite{TFLO, Stanisic_2022}. Idle qubits are protected by XY4 sequences, and each layer of CZ gates is twirled to convert coherent gate errors into stochastic Pauli noise; the $10\,240$ shots for each circuit are distributed over $128$ randomizations.

The dominant gate noise is mitigated with TFLO. For each number of Trotter steps $r$, $12$ training circuits gate-by-gate identical to the evolution circuit are executed with $V=0$, so that the rotations of the fragment $W$ have zero angles. The rotations are kept as parametrized gates, so the transpiler does not remove the CNOT ladders from the gadgets in Sec.~\ref{sec:codesing}, and the training circuits have the same two-qubit gate content as the evolution circuits. At $V=0$, every fragment of Eq.~\eqref{eq:TrotterStepFragments} is a Gaussian unitary, and the ideal values of the observables, including the Trotter error of the executed schedule, can be computed in polynomial time from the single-particle correlation matrix, with $E_V$ obtained by the Wick theorem. The training circuits start from $|\psi_0\rangle$ and span $Jt$ uniformly up to $1.2$ times the largest evolution time with $r$ steps. For each observable and $r$, the ideal values are fitted by least squares to the model from Refs.~\cite{HubbardEvolutionGoogle, HubbardEvolutionQuantinuum}:
\begin{equation}\label{eq:TFLOCalibration}
    O_\text{ideal} = a\cdot O_\text{noisy} + c\cdot Jt + b.
\end{equation}
The fitted $a,\ c $ and $b$ are then used to rescale the production data. Since the circuit at $t=0$ contains only the state preparation, no time dependence can be trained there, and this point is neither mitigated nor shown. Further details of the calibration are given in App.~\ref{app:TFLO}.

Fig.~\ref{fig:ErrorMitigation} quantifies the effect of each mitigation layer, adding one at a time, on the time-averaged deviation $\delta_O$ from the Trotterized reference. Dynamical decoupling, twirling and TREX leave $\delta_O$ essentially unchanged. The raw deviation is dominated by the damping due to gate noise, to which readout errors contribute only a few percent. Twirling slightly increases the deviation, since coherent errors that partially cancel in the bare circuits become stochastic and accumulate; its purpose is to make the noise compatible with the model of Eq.~\eqref{eq:TFLOCalibration}. Most of the improvement comes from TFLO, which reduces $\delta_O$ by about an order of magnitude.

Symmetries of the model provide an additional possibility of mitigation through postselection. The fermion parity is conserved trivially, since BKSF encodes only even-parity states, so this symmetry is satisfied by construction regardless of the noise. The particle number $\hat N=\sum_jn_j$, in contrast, is conserved exactly by the noiseless circuit, but not in the presence of noise, so discarding the shots whose final particle number differs from that of $|\psi_0\rangle$ is a valid filter. In our setting, however, it cannot be combined with TREX, which corrects expectation values rather than individual shots, nor applied to the current $\mathcal J$, whose measurement settings read part of the data qubits in the $\sigma^x$ basis. For $I$ and $E_V$, it changes the results after TFLO only marginally. Additionally, our construction provides a natural set of detectors for observable-ranked postselection (ORP)~\cite{ORP}. The parity ancillas, absent in standard encodings, return $|0\rangle$ at the end of the noiseless circuit, so their terminal readouts flag errors at no additional gate cost. ORP ranks these detectors by how much each one shifts the measured observable, and postselects only on the highest-ranked ones. Applied to the raw data, ORP reduces $\delta_O$ more than dynamical decoupling, twirling and TREX, but combined with TFLO it slightly increases the final deviation. We attribute this to the state dependence of postselection. Even though the same detectors, from a single ranking, are applied to all circuits, the accepted shots differ between the noninteracting training states and the interacting evolution states, so a single affine map, Eq.~\eqref{eq:TFLOCalibration}, no longer describes both. We therefore report the results of Fig.~\ref{fig:hardwareevolution} without postselection. 

\subsection{Classical benchmarking}\label{sec:TensorNetworks}
For the $62$-mode lattice run on hardware, exact diagonalization is out of reach. However, for $Jt\leq 1$ the entanglement remains low enough for matrix product state (MPS)~\cite{MPS1992, MPSVerstraete} simulations. Two MPS references, both starting from the Fock state $|\psi_0\rangle$ of Eq.~\eqref{eq:psi0}, are computed in order to separate the noiseless Trotter error from the effects of hardware noise.

The continuous-time reference approximates $e^{-iHt}|\psi_0\rangle$ independently of the hardware Trotter schedule (edge coloring, fragment order and routing). The state is represented as an MPS with $U(1)$ particle-number symmetry and evolved with the second-order $W^{\mathrm{II}}$ matrix product operator (MPO) approximation of $\exp (-iH \delta t)$~\cite{WII_approx}, as implemented in TeNPy~\cite{tenpy}.

The Trotterized reference applies the second-order step $S_2$ of Eq.~\eqref{eq:TrotterStepFragments}, with the same fragments, fragment order and number of steps as the hardware circuits. On the codespace, each BKSF Pauli string equals the corresponding fermionic operator, so each rotation of the circuit equals the exponential of a fermionic operator; these exponentials are applied directly to the MPS as two-site gates, after bringing non-adjacent modes together with fSWAP gates~\cite{TNSwaps}. This procedure is known as time-evolving block decimation (TEBD)~\cite{TEBD,TEBD2,OverviewTN} and reproduces the noiseless hardware evolution, including its Trotter error, up to truncation.

Both references use bond dimension $\chi_\text{max}=2048$. Their truncation and time-step errors, estimated in App.~\ref{app:TN}, are below the statistical error bars of the mitigated data at all times. The difference between the two references therefore gives the Trotter error of the executed schedule, which is compared with the deviation of the mitigated data in Sec.~\ref{sec:Results}.

\section{Conclusions and discussion}\label{sec:conclusions}
We have shown that codesigning the circuit construction of a local fermionic encoding with the device topology converts the locality of its Pauli strings into shallow, routing-free circuits. Concretely, for the BKSF encoding of the honeycomb lattice, the heavy-hex coupling map is the subdivision of the fermionic graph, so data qubits sit on the edge vertices and ancillas on the lattice vertices. We proved that ordering edges by a proper edge coloring (Theorem~\ref{th:MinimumPauliWeightOrdering}) yields strings of minimal Pauli weight. Using the ancillas as parity accumulators, with gadgets scheduled by bond color, gives a second-order Trotter step that requires no routing, has a two-qubit depth of $36$ independent of system size, and has a gate count linear in the number of modes. The same Pauli strings compiled with a generic layout and routing require $3.6\times$ more gates and a $37\times$ larger depth already at $N=62$, with a depth that grows with the size of the system. Bounded Pauli weight alone therefore does not guarantee shallow circuits under constrained connectivity: it is the codesign of encoding and topology that makes the locality usable.

The comparison with Jordan--Wigner fSWAP networks locates the point at which the codesigned approach becomes advantageous. At the sizes of our experiment, Jordan--Wigner remains cheaper, but its depth grows as $N^{0.51}$ and its gate count as $N^{1.47}$. The codesigned circuits thus become shallower beyond a $6\times 6$ patch, with a gain that increases with system size, at the cost of about $2.5N$ qubits.

On \texttt{ibm\_boston} we simulated the $t$--$V$ model on $62$ modes using $144$ qubits. The observables were mitigated by combining dynamical decoupling, Pauli twirling, TREX, and TFLO trained on the noninteracting limit, with TFLO providing most of the improvement. The normalized deviation from the Trotterized tensor-network reference drops from $0.49$--$0.62$ for the raw data to $0.05$--$0.08$ for the imbalance, interaction energy, and current. We attribute the residual deviation to the affine noise model underlying TFLO, which becomes less accurate for deeper circuits.

Several directions remain open. First, the unitary codespace projection has a depth that grows with system size; measuring the stabilizers through the ancillas and applying feed-forward corrections would make it constant, once mid-circuit measurements become sufficiently fast. Second, the ancillas, which act as parity accumulators within each Trotter step, could be incorporated into the code: encoding $|\mathcal V|-1$ logical qubits on all $|\mathcal E|+|\mathcal V|$ qubits requires the same number of stabilizers as the present layout, so it adds no qubit overhead and could increase the code distance, as in generalized superfast encodings and Majorana loop stabilizer codes~\cite{GSEs, MajoranaLoop}. Third, the spinless model studied here lacks the on-site coupling of the spinful Hubbard model, which would require connecting two copies of the lattice beyond the heavy-hex connectivity. Finally, the construction relies on the coupling map containing the subdivision of the fermionic graph, and devices with this property are uncommon for lattices of a higher degree, such as the square lattice. Codesigns in a similar spirit for other connectivities may nevertheless reduce the pre-asymptotic overhead relative to Jordan--Wigner, moving the crossover to smaller sizes and extending the system sizes that can be simulated within the gate budget of current hardware.
\vspace{5pt}
\begin{acknowledgments}
\vspace{-10pt}
    FP and MG are supported by CERN through the CERN Quantum Technology Initiative. The authors acknowledge the Quantum Algorithm Engineering team at IBM for their continuous support during the development of this project. This work has been partially funded by the Eric \& Wendy Schmidt Fund for Strategic Innovation through the CERN Next Generation Triggers project under grant agreement number SIF-2023-004. V.D. acknowledges the support from the Dutch National Growth Fund (NGF) through the Quantum Delta NL programme. V.D. also acknowledges support from the Dutch Research Council (NWO/OCW) through the Quantum Software Consortium programme (project no. 024.003.037). This work was co-funded by the European Union under Horizon Europe through the ERC Consolidator Grant BeMAIQuantum (grant agreement no. 101124342). J.T. acknowledges the support received from the European Union's Horizon Europe research and innovation programme through the ERC StG FINE-TEA-SQUAD (Grant No.~101040729). J.T. also acknowledges the support received by the Dutch National Growth Fund (NGF), as part of the QDNL programme. Funded by the European Union. Views and opinions expressed are however those of the authors only and do not necessarily reflect those of the European Union or the European Research Council Executive Agency. Neither the European Union nor the granting authority can be held responsible for them.
\end{acknowledgments}
\bibliography{bibliography}
\appendix
\section{Dispersion relation of the free theory}\label{app:dispersion}
\begin{figure}
    \centering
    \includegraphics[width=\linewidth]{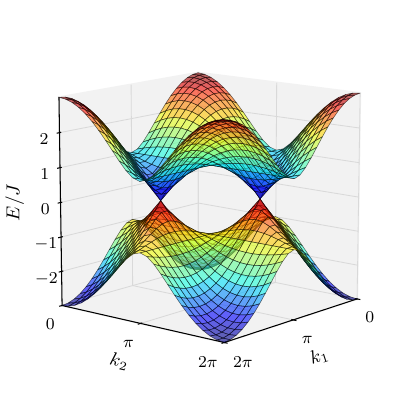}
    \caption{\justifying{\textbf{Dispersion relation of the free theory.} Single-particle dispersion relation of the Hamiltonian in Eq.~\eqref{eq:Hamiltonian} with $V=0$. The two bands are shown over a single reciprocal lattice cell.}}
    \label{fig:dispersionrelation}
\end{figure}
At $V=0$, the model reduces to nearest-neighbor hopping on the honeycomb lattice. The lattice is bipartite, so every bond joins a site of sublattice $A$ to one of sublattice $B$. We take a two-site unit cell with nearest-neighbor vectors, $\boldsymbol\delta_1=(1,0)$, $\boldsymbol\delta_{2,3}=\left(-\frac{1}{2},\pm\frac{\sqrt3}{2}\right)$, Bravais vectors $\mathbf a_{1,2}=\boldsymbol\delta_1-\boldsymbol\delta_{2,3}$, and reduced momenta $k_j=\mathbf k\cdot\mathbf a_j$. The Fourier transform of $a_{\sigma\mathbf k}$, where $\sigma\in \{A, B\}$ denotes the sublattice, in the cell gauge gives $H_\text{hop}=\sum_{\mathbf k}\psi^\dagger_{\mathbf k}h(\mathbf k) \psi_{\mathbf k}$, with $\psi_{\mathbf k}=(a_{A\mathbf k},a_{B\mathbf k})^T$ and
\begin{equation}
    \begin{aligned}
    h(\mathbf k)&=\begin{pmatrix}0&f(\mathbf k)\\
    f^*(\mathbf k)&0\end{pmatrix},\\
    f(\mathbf k)&=-J\left(1+e^{-ik_1}+e^{-ik_2}\right).
    \end{aligned}
\end{equation}
The spectrum is therefore
\begin{equation*}
    E_\pm(\mathbf k)=\pm |f(\mathbf k)|,
\end{equation*}
which is plotted in Fig.~\ref{fig:dispersionrelation}. 

The bands touch, $E_\pm=0$, at $K=(2\pi/3,4\pi/3)$ and $K'=(4\pi/3,2\pi/3)$. Expanding around them, $\mathbf k=\mathbf K +\mathbf q$, the zeroth order cancels and $|f(\mathbf K+\mathbf q)|=v_F|\mathbf q| +\mathcal O(q^2)$ with $v_F=3J/2$, and likewise at $K'$. Since the dispersion is linear, $K$ and $K'$ are Dirac points: around each, the sublattice amplitudes form a two-component massless Dirac fermion, and the two valleys combine into a single four-component Dirac field $\Psi$ with low-energy Lagrangian $\mathcal L=i\bar\Psi\gamma^\mu \partial_\mu\Psi$, in units $v_F=1$~\cite{Herbut_2009}. A staggered potential $\mu\sum_j\varepsilon_jn_j$ opens a gap, $E_\pm=\pm\sqrt{|f(\mathbf k)|^2 +\mu^2}$, and in the representation of Ref.~\cite{Herbut_2009} it becomes the Dirac mass $\mu\bar\Psi\Psi$, which breaks the $\mathbb Z_2$ symmetry exchanging the two sublattices. At low energies, the sublattice imbalance $I$ of Eq.~\eqref{eq:Imbalance} is therefore the lattice counterpart of the condensate $\langle\bar\Psi\Psi\rangle$.

\section{Proof of Optimal BKSF ordering}\label{app:ProofOptimalOrdering}
In Sec.~\ref{sec:GadgetDecomposition}, we used Theorem~\ref{th:MinimumPauliWeightOrdering} to minimize the maximum Pauli weight of the hopping term. In this appendix, we prove this theorem and extend the upper bound to graphs that are not regular, such as finite patches with open boundaries.
\begin{proof}
    Fix an edge $e=(j,k)\in \mathcal E$ and let $p_j(e)\in \{0, \ldots, \Delta-1\}$ be the position of $e$ in the local ordering at $j$, i.e., the number of edges incident to $j$ that precede $e$. Let $L_j(e)$ and $R_j(e)$ be the sets of edges incident to $j$ that come before and after $e$, respectively. Since $G_f$ is $\Delta$-regular,
    \begin{equation*}
        |L_j(e)| = p_j(e),\qquad |R_j(e)| = \Delta - p_j(e) - 1.
    \end{equation*}
    Denoting by $\sigma^z_S$ the product of $\sigma^z$ over the qubits of the edges in $S$, Eq.~\eqref{eq:BKSFoperators} gives, up to a phase,
    \begin{equation*}
        \tilde A_{jk} = \sigma^x_{e} {\sigma^z_{L_{j}(e)}\sigma^z_{L_{k}(e)}}, \qquad \tilde B_j={\sigma^z_{L_{j}(e)}\sigma^z_e\sigma^z_{R_{j}(e)}}.
    \end{equation*}
    From Eq.~\eqref{eq:BKSFhopping}, the hopping term is a linear combination of $\tilde A_{jk}\tilde B_k$ and $\tilde B_j\tilde A_{jk}$. Using $(\sigma^z_{L_k(e)})^2=(\sigma^z_{L_j(e)})^2=\identity$ and $\sigma^x_e\sigma^z_e=-\sigma^z_e\sigma^x_e=-i\sigma^y_e$,
    \begin{equation*}
        \begin{aligned}
            \tilde A_{jk}\tilde B_k &= \sigma^x_{e} {\sigma^z_{L_{j}(e)}\sigma^z_{L_{k}(e)}}{\sigma^z_{L_{k}(e)}\sigma^z_e\sigma^z_{R_{k}(e)}}\\
            &=-i\sigma^y_e\sigma^z_{L_{j}(e)}\sigma^z_{R_{k}(e)},\\
            \tilde B_j \tilde A_{jk} &= i\sigma^y_e\sigma^z_{L_{k}(e)}\sigma^z_{R_{j}(e)}.
        \end{aligned}
    \end{equation*}
   Their Pauli weights are
    \begin{equation*}
        \begin{split}
            |\tilde A_{jk}\tilde B_k| = 1+|L_{j}(e)| + |R_{k}(e)| = \Delta + p_j(e) - p_k(e),\\
            |\tilde B_j \tilde A_{jk}| = 1+|L_{k}(e)| + |R_{j}(e)| = \Delta + p_k(e) -p_j(e),
        \end{split}
    \end{equation*}
    so that $w(e)=\Delta+|p_j(e)-p_k(e)|$. Since $|p_j(e)-p_k(e)|\le\Delta-1$,
    \begin{equation*}
        \Delta\le w^*\le 2\Delta-1 ,
    \end{equation*}
    with $w^*=\Delta$ if and only if $p_j(e)=p_k(e)$ for every $e\in\mathcal E$. In that case, the map $c(e):=p_j(e)=p_k(e)$ is well defined and assigns distinct labels to the edges incident to any vertex, i.e., $c$ is a proper $\Delta$-edge-coloring of $G_f$. Conversely, given a proper $\Delta$-edge-coloring $c$, setting $p_j(e)=c(e)$ at each vertex defines a valid local ordering, since incident edges have distinct colors, and it satisfies $p_j(e)=p_k(e)$ for every edge.
\end{proof}
\begin{corollary}\label{cor:boundaryordering}
    Let $G_f$ be a simple graph with maximum degree $\Delta$ and a proper $\Delta$-edge-coloring $c$. Ordering the edges at every vertex by increasing color gives $w(e)\le\Delta$ for every edge, with equality if both endpoints have degree $\Delta$.
\end{corollary}
\begin{proof}
    With the edges ordered by increasing color, $L_j(e)=\{l\ni j:\,c(l)<c(e)\}$ and $R_j(e)=\{l\ni j:\,c(l)>c(e)\}$. Since the colors at $j$ are distinct and lie in $\{0,\ldots, \Delta -1\}$, $|L_j(e)|\le c(e)$ and $|R_j(e)|\le\Delta-1-c(e)$, with equality if $j$ has degree $\Delta$. Therefore
    \begin{equation*}
        \begin{gathered}
            |\tilde A_{jk}\tilde B_k| = 1+|L_j(e)|+|R_k(e)|\\ \le 1+c(e)+\Delta-1-c(e) = \Delta ,
        \end{gathered}
    \end{equation*}
    and likewise $|\tilde B_j\tilde A_{jk}|\le\Delta$, with equality if both endpoints have degree $\Delta$.
\end{proof}

\section{Codesign implementation details}\label{app:codesgnimplementation}
This appendix gives the gate-level construction of the Trotter step summarized in Secs.~\ref{sec:GadgetDecomposition} and~\ref{sec:TrotterStructure}. We first derive the support of the hopping strings under the coloring order and describe the gadgets that implement them (App.~\ref{app:gadgets}), and then explain how the gadgets of each string are scheduled in parallel and chained within and across fragments (App.~\ref{app:emission}). Throughout, we use the labels of Fig.~\ref{fig:BKSF_graph_codesign}b for the qubits around bond $e=(j,k)$.

\subsection{Gadgets}\label{app:gadgets}
Under BKSF, the hopping strings act as $\sigma^y$ on $q_e$ and as $\sigma^z$ on a subset of the legs that depends on the local ordering of the edges around each vertex, since $\tilde A_{jk}$ acts with $\sigma^z$ on the edges preceding $e$ at $j$ and at $k$, Eq.~\eqref{eq:BKSFoperators}. Multiplying $\tilde A_{jk}$ by $\tilde B_j$ complements its $\sigma^z$ set at $j$ and maps $\sigma^x_{q_e}$ to $\sigma^y_{q_e}$ up to a phase; multiplying by $\tilde B_k$ does the same at $k$. With the coloring order of Eq.~\eqref{eq:ColouredHopping}, $\tilde B_j\tilde A_{jk}$ acts on $2-c(e)$ legs at $j$ and on $c(e)$ legs at $k$, and $\tilde A_{jk}\tilde B_k$ the other way around. Hence, for $c(e)=0$, $\tilde B_j\tilde A_{jk}$ acts on both legs at $j$ and on none at $k$, and $\tilde A_{jk}\tilde B_k$ is its mirror image; similarly for $c(e)=2$. For $c(e)=1$, instead, both strings are two-sided, acting on one leg at $j$ and one at $k$. At the boundary, a missing leg can reduce a two-sided string to a one-sided one, which is then implemented with a star.

In the star, circuit (i) of Fig.~\ref{fig:BKSF_graph_codesign}c, each qubit of the support is the control of a CNOT targeting the common ancilla, which is rotated with $R_z$, and the ladder is uncomputed. On bonds of color $0$ and $2$, the two one-sided strings accumulate on different ancillas and share only $q_e$, which is a control in both. Both strings $\tilde B_{j}\tilde A_{jk}$ and $\tilde A_{jk}\tilde B_k$ are therefore executed in parallel, with $12$ CNOTs over $6$ two-qubit layers per bond.

In the double star for a two-sided hopping string, Fig.~\ref{fig:BKSF_graph_codesign}c(ii), $a_L$ and $a_R$ each collect one leg and are fed into $q_e$ by CNOTs targeting it; $q_e$ is rotated, and the circuit is uncomputed, for a total of $8$ CNOTs. Since $q_e$ is the target, its own parity enters the rotation, as required by $\sigma^y_{q_e}$. Since both strings of a bond are rotated on $q_e$, they cannot be executed in parallel; App.~\ref{app:emission} describes how they are chained. For $\tilde B_j\tilde B_k$, instead, $q_e$ is not in the support. In this case, $a_L$ also collects $q_e$ with a CNOT $q_e\to a_L$, so that $q_e$ enters twice and cancels when $a_L$ is fed into it. The circuit then contains both vertex parities. After collecting $q_1,q_2,q_e$, the ancilla $a_L$ holds the parity of $\tilde B_j$, and after the feed from $a_R$, $q_e$ holds the parity of $\tilde B_k$. Inserting $R_z$ rotations at these two points implements the full density--density term of Eq.~\eqref{eq:BKSFdensity}, so no separate circuit for the vertex terms is needed. The resulting gadget, Fig.~\ref{fig:BKSF_graph_codesign}c(iii), uses $14$ CNOTs.

\subsection{Gadget emission and chaining}\label{app:emission}
A Trotter step of constant depth requires that, within each fragment of Eq.~\eqref{eq:TrotterStepFragments}, the gadgets of different bonds are executed in parallel. In addition, the overhead is reduced by not uncomputing and recomputing the parity stored on an ancilla between consecutive rotations: only the qubits that change are added or removed. Unless stated otherwise, gate counts and two-qubit depths refer to the circuits before transpilation.

In the hopping fragments, each vertex has at most one incident bond of a given color, so each ancilla serves a single bond. In $H_0$ and $H_2$, every string is one-sided, Eq.~\eqref{eq:ColouredHopping}. The fragment is therefore a single layer of stars, one per ancilla. Every data qubit is a control for the two ancillas at its endpoints, and every ancilla has three controls. The CNOTs therefore form a bipartite graph of maximum degree $3$, which admits a proper $3$-edge-coloring~\cite{KonigTheorem}. Ordering the CNOTs into each ancilla by this coloring ensures that no qubit takes part in two gates at the same time, so the fragment has the depth $6$ of a single layer of stars.

In $H_1$, the two strings of a bond are two-sided. With the labels of Fig.~\ref{fig:BKSF_graph_codesign}b, where $q_1,q_3$ have color $0$ and $q_2,q_4$ color $2$,
\begin{equation*}
\begin{aligned}
    \tilde A_{jk}\tilde B_k &\propto \sigma^y_{q_e}\sigma^z_{q_1} \sigma^z_{q_4},\\
    \tilde B_j\tilde A_{jk} &\propto\sigma^y_{q_e}\sigma^z_{q_2}\sigma^z_{q_3},
\end{aligned}
\end{equation*}
so their $\sigma^z$ supports are complementary. After the first rotation, the ancillas are not uncomputed: $a_L$ ($a_R$) additionally collects $q_2$ ($q_3$) and is fed into $q_e$ again, removing the legs of the first string and adding those of the second, so that $q_e$ holds the parity of $\tilde B_j\tilde A_{jk}$ for the second rotation. The fragment uses $16$ CNOTs per bulk bond, as two sequential double stars, but at a two-qubit depth of $10$ instead of $12$.

The fragment $W$ contains $\tilde B_j\tilde B_k$ for every bond, so each ancilla takes part in up to three rotations. The bonds are processed in three rounds, one per color, and the ancillas keep their parity between rounds. In each round, one endpoint $j$ of each bond $e=(j,k)$ holds the full parity of $\tilde B_j$, and the other endpoint holds the parity of its legs with $q_e$ excluded. Feeding both ancillas into $q_e$ leaves on it the parity of $\tilde B_j\tilde B_k$, since $q_e$ enters twice and cancels. Between rounds, each ancilla only adds or removes the leg that changes. Each on-site rotation $\tilde B_j$ is applied once, on whichever qubit holds the full parity of vertex $j$: the ancilla of a full endpoint, or $q_e$ after the feed from the other endpoint, as in Fig.~\ref{fig:BKSF_graph_codesign}c(iii). The fragment has a two-qubit depth of $19$.

Each fragment is emitted with its ancillas returned to $\ket 0$, but consecutive fragments recompute much of the parity that the previous one has just uncomputed. Since the outer and central factors of Eq.~\eqref{eq:TrotterStepFragments} are emitted once, every step after the first adds $H_1+2H_2+2H_0+W$, with a two-qubit depth that amounts to $53$. Transpilation with Qiskit at optimization level $3$ reduces this depth to $36$ layers, mainly by canceling the uncomputation and recomputation of parities between consecutive fragments.

\section{Fermionic SWAP network}\label{app:fSWAPimplementation}
\begin{figure}[t]
    \centering
    \includegraphics[width=\linewidth]{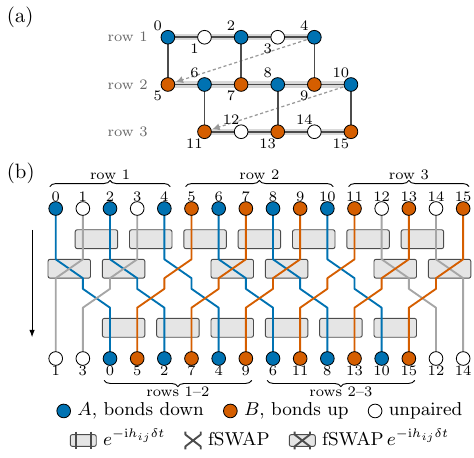}
    \caption{\justifying{\textbf{Fermionic SWAP network.} (a) Brick wall drawing of the honeycomb lattice and row-by-row mode ordering, (b) fSWAP layers required to interleave the modes of a $2\times 2$ honeycomb lattice; gray squares represent the hopping rotation and crossed lines fSWAP gates, and the two gates can be combined. The honeycomb lattice is bipartite, and in the bulk, every site of sublattice $A$ has a vertical bond with the site of sublattice $B$ directly below it, and conversely. The fSWAP network is built by moving the sites of sublattice $A$ toward the following row and the sites of sublattice $B$ toward the preceding one.}}
    \label{fig:fswapnetwork}
\end{figure}
\begin{figure*}[t!]
    \centering
    \includegraphics[width=\linewidth]{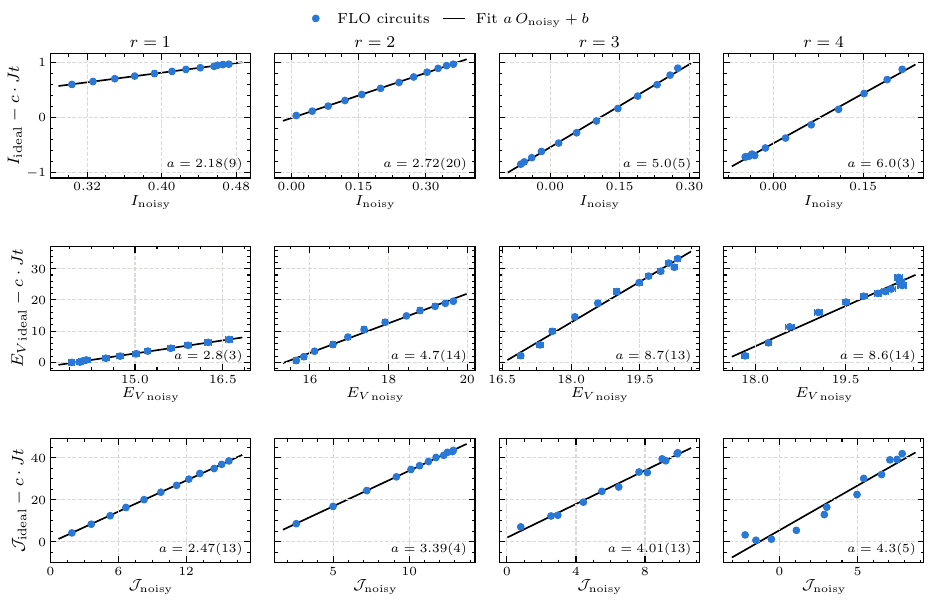}
    \caption{\justifying{\textbf{TFLO fit of Eq.~\eqref{eq:TFLOCalibration}.} Ideal versus noisy values of the imbalance (first row), the interaction energy, interpreted here as a general density correlation with coupling $V=1$ (second row), and the current (third row) for the $12$ FLO training circuits; each column corresponds to a different $r$. Ideal values are computed classically and include the Trotter error of the executed schedule. Noisy values are measured on \texttt{ibm\_boston} with dynamical decoupling, Pauli twirling and TREX. To show the three-parameter fit of Eq.~\eqref{eq:TFLOCalibration} in two dimensions, the term $c\cdot Jt$ is subtracted from the ideal values, so that the model reduces to $O_\text{ideal}-c\cdot Jt=a\cdot O_\text{noisy}+b$. Error bars are bootstrap estimates over the $128$ twirling randomizations and may be smaller than the markers, while the uncertainties quoted for $a$ are obtained from the least-squares fit.}}
    \label{fig:tflocalibration}
\end{figure*}
The Jordan--Wigner transformation~\cite{JordanWigner} fixes a linear ordering of the modes and stores the occupation of mode $j$ in qubit $q_j$ ($\ket 0$ empty, $\ket 1$ occupied), while the parity of the modes preceding $j$ is carried by the qubits $\{q_s\}_{s<j}$. For instance, for $j<k$ the hopping term is
\begin{equation}
    a_j^\dagger a_k + \mathrm{h.c.} = \frac{1}{2}\left(\sigma^x_j\sigma^x_k+\sigma^y_j\sigma^y_k\right)\prod_{j<s<k} \sigma^z_s,
\end{equation}
while the density--density terms are local in the ordering, $n_jn_k=(\mathbb I-\sigma^z_j) (\mathbb I-\sigma^z_k)/4$. For a snake ordering along the rows of an $L_1\times L_2$ patch, bonds within a row connect consecutive modes, while bonds between neighboring rows have weight $\mathcal O(L_2)$, i.e., $\mathcal O(\sqrt N)$ for $L_1\approx L_2$. Since strings of different bonds overlap, they cannot be executed in parallel, and the Trotter-step depth grows with the system size. 

The non-local $\sigma^z$ strings can be avoided using fSWAP networks~\cite{Linear_fSWAP}, which trade the long Pauli strings for additional circuit depth. In the linear order, swapping two neighboring modes introduces a $(-1)$ sign when both are occupied; this operation is implemented by the fSWAP gate, which can be compiled with two CNOTs. Therefore, layers of fSWAPs can be designed to exchange modes such that every hopping term becomes local at least once in the reordering.

To build the fSWAP network used for the comparison in Fig.~\ref{fig:gatecounts}, the honeycomb is drawn as a brick wall with the chains running horizontally, Fig.~\ref{fig:fswapnetwork}a, and the modes are ordered row by row, always in the same direction. In this configuration, every mode of sublattice $A$ bonds with modes from the following row, while every mode of sublattice $B$ bonds with a mode of the preceding row. First, we apply the bonds that are already adjacent, which lie within the rows, except those whose modes are exchanged during the reordering. Second, we use an odd--even transposition sort~\cite{EvenOddTransportation} to reach an ordering with local vertical bonds, Fig.~\ref{fig:fswapnetwork}b: $A$ modes move toward the following row and $B$ modes toward the preceding one, each by about half a row, so that all vertical bonds become local. Whenever a hopping term needs to be applied to a pair of modes that has to be swapped, the fSWAP is merged with the hopping and density--density terms, using $3$ CNOTs instead of the $5$ needed for the swap and the rotation separately. Finally, the vertical bonds are applied in the final ordering. The second-order Trotter step consists of this sweep followed by its mirror image, each for half a time-step, which restores the initial ordering. Bond layers between consecutive steps are merged into one.

\section{TFLO}\label{app:TFLO}
TFLO~\cite{TFLO} is a learning-based mitigation method for fermionic simulations~\cite{Stanisic_2022, HubbardEvolutionGoogle, HubbardEvolutionQuantinuum}. As in Clifford data regression (CDR)~\cite{CDR}, training circuits that share the structure of the target circuit, but whose ideal expectation values can be computed classically, are used to learn a map from noisy to ideal expectation values. In TFLO, the training circuits are fermionic linear optics (FLO) circuits. 

The map is motivated by a global depolarizing-type channel~\cite{TFLO}, $\rho_{\boldsymbol{\theta}}\mapsto p \rho_{\boldsymbol{\theta}} + (1-p)\sigma$, where $\rho_{\boldsymbol{\theta}}$ is the ideal output state for circuit parameters $\boldsymbol{\theta}$, and $\sigma$ and $p$ are a fixed state and a scalar, respectively, which depend on the gate content of the circuit but not on $\boldsymbol{\theta}$. For an observable $O$,
\begin{equation}\label{eq:depolarizingnoisemap}
    O_\text{noisy}(\boldsymbol{\theta}) = p\Tr (O \rho_{\boldsymbol{\theta}}) + (1-p)\Tr (O\sigma),
\end{equation}
where $O_\text{ideal}(\boldsymbol\theta)=\Tr(O\rho_{\boldsymbol\theta})$. This relation is inverted by an affine map. Following Refs.~\cite{HubbardEvolutionGoogle, HubbardEvolutionQuantinuum}, we add a term linear in time that absorbs the residual dependence of the noisy signal on the rotation angles, which yields Eq.~\eqref{eq:TFLOCalibration}. Although this map does not capture all the possible errors on hardware~\cite{Stanisic_2022}, the training data are consistent with this affine model, Fig.~\ref{fig:tflocalibration}.

At $V=0$, the Hamiltonian in Eq.~\eqref{eq:Hamiltonian} contains only hopping terms, which are quadratic in the fermionic operators. Therefore, its Trotterized evolution is a FLO circuit, which can be simulated classically in polynomial time~\cite{knill2001FLO, Terhal_2002, Surace_2022}. Each Trotter fragment acts on the modes as an $N\times N$ unitary, and the full circuit acts as their product $U$. The factors in $U$ are ordered as in the hardware circuit, Eq.~\eqref{eq:TrotterStepFragments}, including the forward and backward passes, so that the training data include the Trotter error of the executed schedule.

The training circuits are obtained by setting the angles associated with $W$ to zero while keeping the CNOT ladders of its gadgets. The rotations are kept as parametrized gates during transpilation, so the training and evolution circuits contain identical two-qubit gates. On IBM hardware, the dominant errors come from two-qubit gates, and the only gates that differ are $R_z$ rotations, which are implemented virtually as frame changes and are effectively error-free~\cite{IBM_rz}. The training circuits are therefore subject to the same noise processes as the evolution circuits. Beyond the form of Eq.~\eqref{eq:TFLOCalibration}, the method assumes that these processes act on the training states and on the interacting production states through the same affine map. This holds exactly for global depolarizing noise~\cite{CDR}, but not, in general, for local noise. 

The fit is possible only if the ideal observable varies across the training set. At $V=0$, the initial state of Eq.~\eqref{eq:psi0} is not an eigenstate of the hopping Hamiltonian, so the particles spread from the occupied sublattice, and $I$ decreases, while $\mathcal J$ and the nearest-neighbor density correlations grow from zero. In the training circuits, $E_V$ is evaluated with the same $V$ as in the evolution circuits; here, it measures the nearest-neighbor density correlations rather than the interaction energy.

For each number of steps $r$, we execute $12$ training circuits with times $Jt$ uniformly spaced up to $1.2$ times the largest evolution time. Each training circuit is run with $10\,240$ shots over $128$ twirling randomizations, using the same dynamical decoupling sequence, twirling and TREX as the production circuits. The parameters $a$, $b$ and $c$ are fitted by least squares separately for each observable.

The quality of the fit decreases with $r$, Fig.~\ref{fig:tflocalibration}. The transfer of the affine map from $V=0$ to $V\neq 0$ is checked a posteriori against the tensor-network reference, Fig.~\ref{fig:hardwareevolution}. Together with the residual deviations at late times discussed in Sec.~\ref{sec:Results}, this comparison indicates that the affine model becomes less accurate for the deepest circuits.
\begin{figure}[t]
    \centering
    \includegraphics[width=\linewidth]{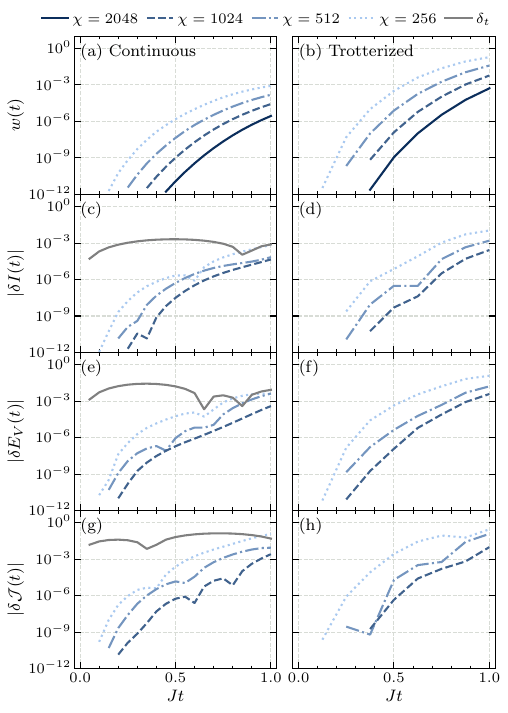}
    \caption{\justifying{\textbf{Convergence of the tensor network references.} Continuous-time (left) and Trotterized (right) references for $\chi_{\max}\in\{256,512,1024,2048\}$. (a,b) accumulated relative discarded weight, (c--h) absolute deviation $|\delta O(t)|=|O_\chi(t)-O_{2048}(t)|$ for the imbalance (c,d), the interaction energy (e,f) and the current (g,h). Gray lines in the left column are the time-step error $\varepsilon_{\delta t}$ defined in Eq.~\eqref{eq:tnerror}. Cusps are due to the signed difference and values smaller than $10^{-12}$ are not shown.}}
    \label{fig:tnconvergence}
\end{figure}
\section{Validation against tensor networks}\label{app:TN}

\begin{table}[tb]
    \centering
    \caption{\justifying{\textbf{Two-qubit resources of the hardware circuits.} Two-qubit gates ($N_{2q}$) and two-qubit depth ($D$) for Jordan--Wigner (JW) and BKSF on the $3\times 7$ lattice as a function of the number of Trotter steps. For BKSF, the total cost (including the codespace projection) is shown separately from that of the Trotter circuit alone. The first row, not executed on its own, is the state-preparation overhead; it is non-zero only for BKSF, since the JW initial state requires single-qubit gates only. The last row, $\Delta_\text{step}$, is the cost of each additional Trotter step: at this size, JW requires $1.5$ times fewer layers and $2.2$ times fewer two-qubit gates per step than BKSF.}}     \label{tab:2qgates}
    \begingroup
    \setlength{\tabcolsep}{8pt}
    \renewcommand{\arraystretch}{1.2}
    \begin{tabular}{@{}
      S[table-format=1.0]
      *{3}{S[table-format=3.0]
           S[table-format=4.0]}
      @{}}
    \toprule
     & \multicolumn{2}{c}{JW}
     & \multicolumn{4}{c}{BKSF} \\
    \cmidrule(lr){2-3} \cmidrule(l){4-7}
     & & & \multicolumn{2}{c}{evolution}
     & \multicolumn{2}{c}{total} \\
    \cmidrule(lr){4-5} \cmidrule(l){6-7}
    {$r$} & {$D$} & {$N_{2q}$}
     & {$D$} & {$N_{2q}$}
     & {$D$} & {$N_{2q}$} \\
    \midrule
    {prep} & 0 & 0 & 0 & 0 & 36 & 467 \\
    \addlinespace[4pt]
    1 & 27 &  708 &  46 & 1809 &  81 & 2276 \\
    2 & 51 & 1335 &  82 & 3210 & 117 & 3677 \\
    3 & 75 & 1962 & 118 & 4611 & 153 & 5078 \\
    4 & 99 & 2589 & 154 & 6012 & 189 & 6479 \\
    \addlinespace[2pt]
    \midrule
    {$\Delta_\text{step}$} & 24 & 627 & 36 & 1401
     & 36 & 1401 \\
    \bottomrule
    \end{tabular}
    \endgroup
\end{table}

Both references are computed with TeNPy~\cite{tenpy}, starting from $|\psi_0\rangle$ of Eq.~\eqref{eq:psi0}, with $J=V=1$ on the $3\times7$ patch. The state is an MPS with $\mathrm{U}(1)$ particle-number symmetry, with maximum bond dimension $\chi_{\max}=2048$ and SVD cutoff $10^{-10}$. The continuous-time reference uses the second-order $W^{\mathrm{II}}$ MPO with time-step $\delta t_\mathrm{MPO}=0.05$. The Trotterized reference applies the circuit schedule of Eq.~\eqref{eq:TrotterStepFragments} with $r=\lceil t/0.25\rceil$ steps of size $\delta t=t/r$ run independently for each $t$. Each rotation is applied as a two-site gate, with fSWAPs bringing non-adjacent modes together.

Truncation and time-step errors are estimated as
\begin{equation}\label{eq:tnerror}
\begin{split}
    \varepsilon_\chi(t) &= \left|O_{\chi_{\max}}(t) - O_{\chi_{\max}/2}(t)\right|,\\
    \varepsilon_{\delta t}(t) &= \frac{\left|O_{\delta t}(t)-O_{\delta t/2}(t)\right|}{3}.
\end{split}
\end{equation}
For the continuous reference the total error is $\varepsilon_\chi+\varepsilon_{\delta t}$, while for the Trotterized reference only $\varepsilon_\chi$ enters, since the Trotter error is part of the quantity being computed.

Figure~\ref{fig:tnconvergence} shows that both references converge with the bond dimension. The accumulated discarded weight $w(t)$, panels (a,b), decreases for each doubling of $\chi$, and the deviations from the $\chi=2048$ result, panels (c--h), decrease with $\chi$ for all three observables, with the $\chi=1024$ curves well below the $\chi=256$ ones. The $\chi=1024$ curve is the truncation error estimate $\varepsilon_\chi$ defined above. In the continuous reference the time-step error (gray) exceeds $\varepsilon_\chi$ for all observables and is the dominant error. The cusps in panels (c)--(h) are zero crossings of the signed difference on the logarithmic scale.

\section{Device run conditions and circuit resources}

\begin{figure}[t]
    \centering
    \includegraphics[width=\linewidth]{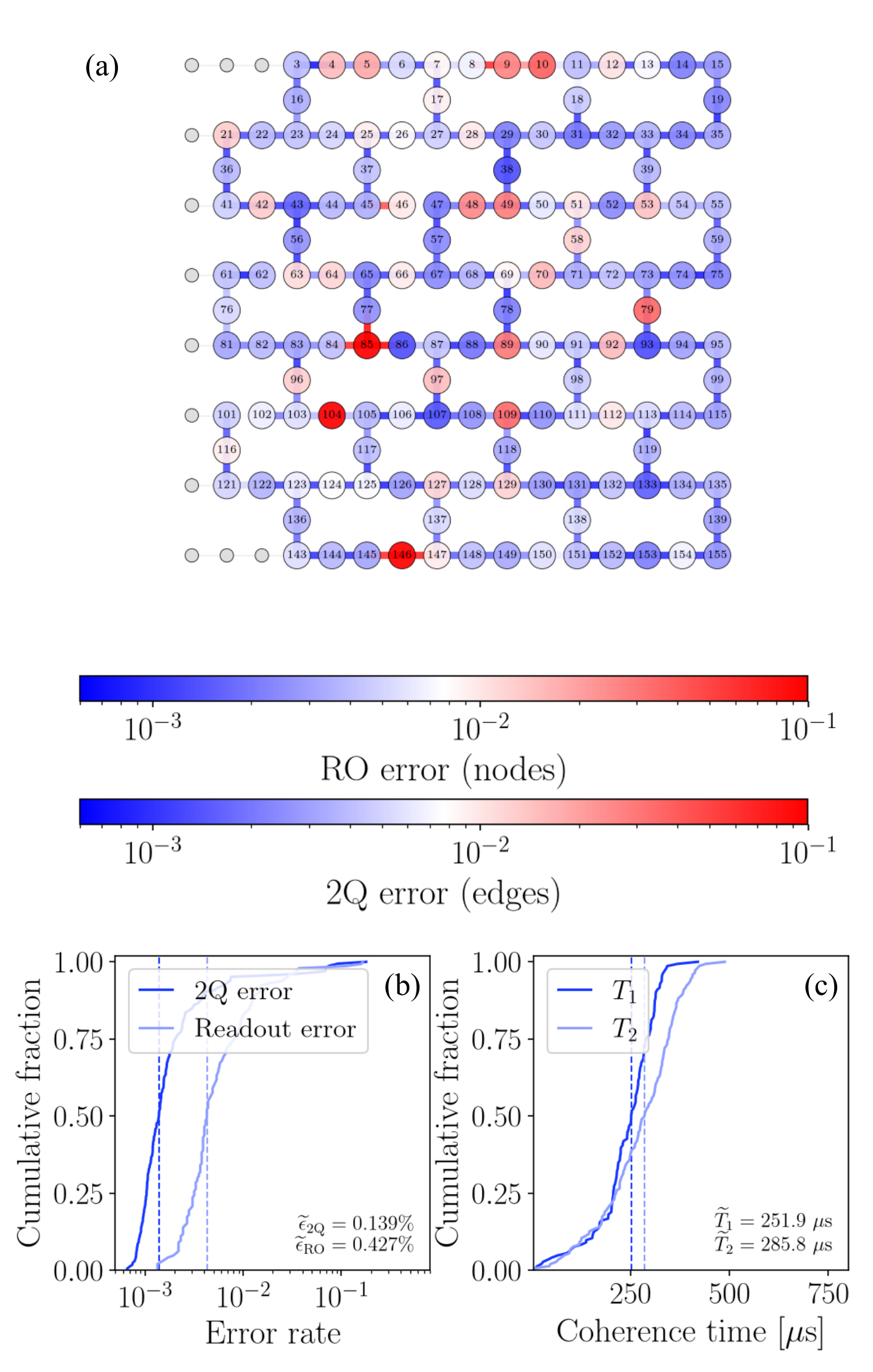}
    \caption{\justifying{\textbf{Hardware calibration data.} (a) Selected layout details on \texttt{ibm\_boston} for the experiments shown in Fig.~\ref{fig:hardwareevolution} of the main text. (b) Cumulative distributions of gate errors and (c) coherence times for the qubits and gates involved in the selected layout.}}
    \label{fig:hardware}
\end{figure}

The Heron r3 processors consist of 156 programmable qubits arranged in a heavy-hex lattice structure. The results presented in this work were specifically obtained using \texttt{ibm$\_$boston}, which can execute a maximum circuits per second of $3.8$ kHz and shows an averaged two-qubit error rate per layered two-qubit gate (EPLG) of $2.407\times 10^{-3}$. Fig.~\ref{fig:hardware} details the run conditions of the device recorded at the time of execution of the results shown in Fig.~\ref{fig:hardwareevolution} in the main text. In (a),  each vertex in the connectivity graph represents the readout error of the qubit, and the connecting edges depict the error rate of the native two-qubit gate (CZ). Restricted to this layout, the distributions of Figs.~\ref{fig:hardware}(b) and~(c) show the cumulative distributions of gate errors and coherence times for the qubits and gates involved.

Table~\ref{tab:2qgates} reports the two-qubit gate counts and depths of the hardware circuits after transpilation. The resource requirements grow linearly with the number of Trotter steps for both mappings, reflecting the repeated application of the Trotter layer. The JW implementation is consistently more efficient for the $3\times7$ lattice, requiring approximately $1.5\times$ fewer two-qubit layers and $2.2\times$ fewer two-qubit gates per additional Trotter step than BKSF. For BKSF, the resource estimates are further decomposed into the Trotter-evolution cost and the one-time overhead arising from state preparation and codespace projection, which becomes relatively less important as the evolution time increases. As discussed in the main text, however, the asymptotic scaling favors the codesigned BKSF approach: whereas the two-qubit gate count of the codesigned BKSF circuits grows linearly with the number of fermionic modes, with an average cost of approximately 17 CZ gates per bond and Trotter step, the corresponding Jordan--Wigner fermionic-SWAP networks exhibit a superlinear scaling of approximately $N^{1.470(4)}$. Consequently, although the constant prefactor of BKSF is larger for the system sizes considered here, its lower asymptotic scaling leads to a crossover beyond roughly $100$ modes, where the two-qubit depth of the codesigned BKSF circuits becomes smaller than that of the Jordan--Wigner implementation.

\end{document}